\documentclass[hidelinks,aps,prx,twocolumn,superscriptaddress,10pt,showpacs,floatfix]{revtex4-2} 

\usepackage{amsmath,amssymb}
\usepackage{mathrsfs}
\usepackage{graphicx}
\usepackage{epstopdf}
\usepackage{bm,color,bbm}
\usepackage{natbib}
\usepackage{csquotes}
\usepackage{fancyhdr}
\usepackage{hyperref}
\newcommand{\nn}{\nonumber}

\begin{document}
\fancyhead{} 
\fancyhead[RO]{\ifnum\value{page}<2\relax\else\thepage\fi}

\title{Dual-Heterodyne Spectroscopy of photon pairs:\texorpdfstring{\\}{ } Direct certification of 28-ebit energy-time entanglement}

\author{James Schneeloch}
\email[Corresponding author: ]{james.schneeloch.1@afrl.af.mil}
\affiliation{Air Force Research Laboratory, Information Directorate, Rome, New York, 13441, USA}

\author{Christopher C. Tison}
\thanks{J.S. and C.C.T. contributed equally to this work.}
\affiliation{Air Force Research Laboratory, Information Directorate, Rome, New York, 13441, USA}

\author{Richard J. Birrittella}
\affiliation{Booz Allen Hamilton, Rome, NY 13441}

\author{Ryan D. Riutta}
\affiliation{Department of Physics, Northeastern University, Boston, Massachusetts 02115, USA}

\author{Samuel Petruescu}
\affiliation{Griffiss Institute, Rome, New York 13441, USA}

\author{Steven J. Bercik}
\affiliation{Department of Physics, Northeastern University, Boston, Massachusetts 02115, USA}

\author{Michael L. Fanto}
\affiliation{Air Force Research Laboratory, Information Directorate, Rome, New York, 13441, USA}

\date{\today}

\begin{abstract}
The energy-time degrees of freedom of photon pairs produced through spontaneous parametric processes are capable of containing massive amounts of entanglement due to the fact that the generated photons' individual and joint bandwidths are decoupled. For pure states, such ratios approximate the Schmidt rank and can exceed $10^{9}$, but experimental demonstrations have only observed on the order of $10^{3}$. In this work, we develop a new technique of dual-heterodyne interference and measure the biphoton bandwidth with unprecedented resolution. Through this approach, we directly certify a lower bound on the entanglement of formation of $28.28\pm0.02$ ebits per photon pair, corresponding to a Schmidt rank greater than $327$ million.
\end{abstract}


\maketitle

\thispagestyle{fancy}

\newpage

\section{Introduction}
Entanglement is a fundamental resource consumed in quantum-enabling technologies. We see it in device-independent quantum secure communication \cite{BennettQuantumTeleportationPRL1993,E91Paper,DengQKDPRA2003,ZhangQuantSecDirectCommPRL2017,Qi15UserQuantumSecureDirectCommLSA2021,ShengOneStepQuantSecDirectCommSciBull2022}, in the more dramatic applications of quantum computing \cite{feynman1986quantum,knill2001scheme,BhartiNISQRMP2022} and simulation (where no speedup over conventional computing occurs without it), and in quantum-enhanced sensing and metrology \cite{GiovannettiSQLScience2004,LloydQuantumIlluminationScience2008} (where entanglement correlations can be leveraged for enhanced signal detection over background noise, as well as for imaging beyond the diffraction limit). Entangled photon pairs, and particularly those generated in nonlinear optics through spontaneous parametric down-conversion (SPDC) and spontaneous four-wave mixing (SFWM), are used for many of these applications.

Energy-time entanglement is a resource that is readily produced by these parametric processes. It is both high-dimensional and can be propagated long distances in fiber optics with minimal distortion, making it an ideal resource for large-scale quantum networking. However, the stringent experimental requirements on resolving frequency and timing to sufficient precision preclude observing the full extent of the entanglement.

There is a substantial experimental history in demonstrating energy-time entanglement, each with one or more of their own caveats. Examples include: introducing measurement-imposed dimension limits as in time-bin entanglement/Franson interference \cite{KwiatFransonInterfPRA1993, FransonPaper1989, TapsterRarityOwensBellIneq4kmFiberPRL1994, PhysRevA.54.R1, PhysRevLett.102.040401, PhysRevLett.121.190401, xavier2025energy}; invoking extra assumptions about the measured system \cite{shalm2013three,PhysRevA.73.031801}; reliance on dispersive optics and phase modulation to eke out higher effective frequency/timing resolutions \cite{nunn2013large,chang2026high}; and assumptions on the physics of the photon-pair generation process itself (i.e. allowing Stimulated Emission Tomography \cite{Liscidini_StimEmitTomog_PRL2013} or ultrafast-optical gating through sum-frequency generation \cite{MacLeanPRL2018}). Optimizing over these resolution limits has met with some success \cite{Mei2020}, but the nature of filtering means that higher resolution trades off with rates in a way that becomes intractable.

However, photon pair statistics need not be determined exclusively through filtering. Indeed, there have been efforts to use two-photon interference to directly characterize elements of the biphoton wavefunction \cite{PhysRevA.86.043823,PhysRevLett.113.183602}, providing context for our work.

Specifically, we develop and demonstrate a means to directly measure the bandwidth of the frequency sum $\sigma(\omega_{1}+\omega_{2})$ of a pair of photons at a resolution far better than any conventional filtering technology. We accomplish this using a dual-heterodyne measurement technique in which each photon in the pair is mixed with its respective local oscillator (as shown in Fig.~\ref{ExpDiagram}). The role of the local oscillators is to down-mix frequency information from $\approx\!\!192$ THz to MHz-scale oscillations in the coincidence count rate. Our method naturally generalizes single-photon heterodyning \cite{wang2025high} to correlated detection events.

We observe a frequency uncertainty $\sigma(\omega_{1}+\omega_{2})/2\pi\approx1.287\pm0.014$ Hz through phase locking our pump and local oscillators to a common frequency comb. Additionally, conventional coincidence counting measurements give us a timing uncertainty $\sigma(t_{1}-t_{2})\approx139\pm0.6$ ps.
Applying previously established entanglement quantification methods \cite{SchneelochPra2018,schneeloch2019quantifying} to these uncertainties allows us to verify an entanglement of formation of at least $28.28\pm0.02$ ebits. As a logarithmic measure, this corresponds to a minimum Schmidt Rank in excess of $327$ million \cite{RevModPhys.81.865} \footnote{The Schmidt rank of a pure state is its number of nonzero Schmidt eigenvalues. For mixed states, the Schmidt rank is the minimum Schmidt rank required over all possible pure state decompositions.}, which is more entanglement than a $107$-quadrillion dimensional joint system can support.

The rest of this work is laid out as follows. In Section \ref{SectionEntanglementCorrelations}, we briefly lay out the quantitative entanglement witness used in this work. In Section \ref{SectionApparatus}, we describe both the concept of dual heterodyne interference, and our expected signal from our setup. We lay out the experimental apparatus and results from our photon pair source in Section \ref{ExpResultsSection}. In Section \ref{LimitsDiscussion} we discuss the implications of our experimental results and technique. Finally, we conclude with a brief summary in Section \ref{ConclusionSection}.

\section{Entanglement from two widths}\label{SectionEntanglementCorrelations}
 
The bounds developed in \cite{SchneelochPra2018} quantify entanglement through correlations by placing a minimum value on the \emph{entanglement of formation} $\mathcal{E}_{F}$, defined as the average number of two-qubit Bell states (i.e., ebits) needed to synthesize copies of a given bipartite entangled state. Specifically, applications of local operations and classical communication map the ensemble of ebits to the target state. Entanglement of formation serves as a quantification standard, even for continuous-variable states such as energy-time entangled photon pairs.

Writing energy in terms of (angular) frequency $\omega\!=\!E/\hbar$ and denoting time by $t$, we can express the entanglement bound as
\begin{subequations}\label{EntEst}
\begin{align}
\mathcal{E}_{F}&\geq\max\{0,\log_{2}(\pi)-h(t_{-})-h(\omega_{+})\},\\
&\geq\max\{0,-\log_{2}\!\left(2e \sigma(t_{-})\sigma(\omega_{+})\right)\}, \label{eq:gaussent}
\end{align}
\end{subequations}
where we define the rotated time and frequency coordinates
\begin{equation}
t_{\pm}\equiv \frac{t_{1}\pm t_{2}}{2},\qquad\qquad\omega_{\pm}\equiv \omega_{1}\pm\omega_{2}, \label{eq:rotatedomegat}
\end{equation}
for later convenience; $\sigma(x)$ is the standard deviation of random variable $x$; $h(x)$ is its continuous Shannon entropy \cite{Cover2006}; and Eq.~\eqref{eq:gaussent} follows because a Gaussian distribution maximizes the entropy for a given standard deviation. 

Quantitative bounds of this form have been utilized to great success in the spatial domain to set the record for the most entanglement verified between photon pairs \cite{schneeloch2019quantifying}. In this way, certification of entanglement is reduced to measuring the distributions of relative arrival time and the frequency sum. 

Since a standard coincidence histogram describes the relative time distribution, the majority of this paper covers our technique to determine the frequency-sum statistics. For a full discussion of classical vs quantum correlations, and the complete hierarchy of information-theoretic bounds leading to the one we use here, see Appendix~\ref{AppEntCorr}.

\section{Predicted Biphoton spectrum from time-tag spectroscopy}\label{SectionApparatus}
Heterodyning is a powerful technique utilizing a nearby optical frequency reference (local oscillator) and the mixing present in intensity detection in order to down-mix frequencies to a baseband where they can be analyzed as RF signals. 

\begin{figure}[t]
\centerline{\includegraphics[width=0.75\columnwidth]{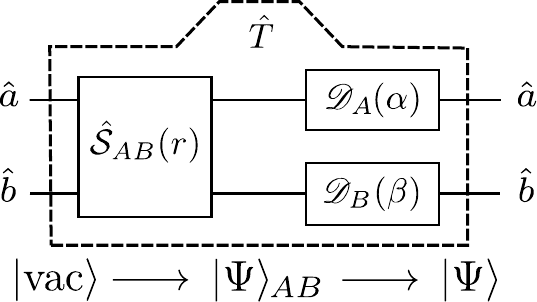}}
\caption{Diagram showing operators acting on the vacuum state $|\text{vac}\rangle$ illustrating the basic setup behind the dual heterodyne biphoton measurement. The photon pairs are generated in modes $\hat{a}$ and $\hat{b}$ via squeezing operator $\hat{\mathcal{S}}_{AB}(r)$, and the subsequent mixing with local oscillators is represented by the coherent state displacements $\mathscr{D}_{A}(\alpha)$ and $\mathscr{D}_{B}(\beta)$. The overall operation to create the final state from $|\text{vac}\rangle$ is given by $\hat{T}$.}\label{DualHeterodyneDiagramShort}
\end{figure}

Our generalization to dual-heterodyning is conveyed in Fig.~\ref{DualHeterodyneDiagramShort}. Here, $\hat{S}_{AB}(r)$ represents a generalized two-mode squeezing operator where $A$ and $B$ represent the collection of broadband modes for the signal and idler photons with joint spectral amplitude $\psi(\omega_{s},\omega_{i})$ and squeezing amount $r$. In the small squeezing regime, 
\begin{equation}
|\psi\rangle_{AB}=\!\Big(\!1\!+\!r\!\!\int \!\!d\omega_{s}d\omega_{i}\psi(\omega_{s},\omega_{i})\hat{a}^{\dagger}(\omega_{s})\hat{b}^{\dagger}(\omega_{i})\Big)|\text{vac}\rangle
\end{equation}
representing our initial biphoton state.

After creation, displacements acting on this biphoton state embody the signal and idler mixing with their local oscillators. These displacement operators obey the relations:
\begin{subequations}
\begin{align}
\hat{D}^\dagger_{A}(\alpha) \hat{a}(\omega) \hat{D}_{A}(\alpha)
&=
\hat{a}(\omega) + \alpha f(\omega),
\\
\hat{D}^\dagger_{B}(\beta) \hat{b}(\omega) \hat{D}_{B}(\beta)
&=
\hat{b}(\omega) + \beta g(\omega),
\end{align}
\end{subequations}
where the local oscillators have amplitudes $\alpha$ and $\beta$ with normalized spectral amplitudes $f(\omega)$ and $g(\omega)$ centered at $\omega_{f}$ and $\omega_{g}$, respectively. This yields the final state before measurement
\begin{equation}\label{StateSimplified}
|\Psi\rangle=\hat{D}_{A}(\alpha)\hat{D}_{B}(\beta)|\psi\rangle_{AB} = \hat{T} |\text{vac}\rangle,
\end{equation}
where we emphasize that coherent state displacements are local operations and leave the amount of entanglement in $|\Psi\rangle$ unaltered relative to $|\psi\rangle_{AB}$.

\begin{figure*}[ht]
\centerline{\includegraphics[width=0.95\linewidth]{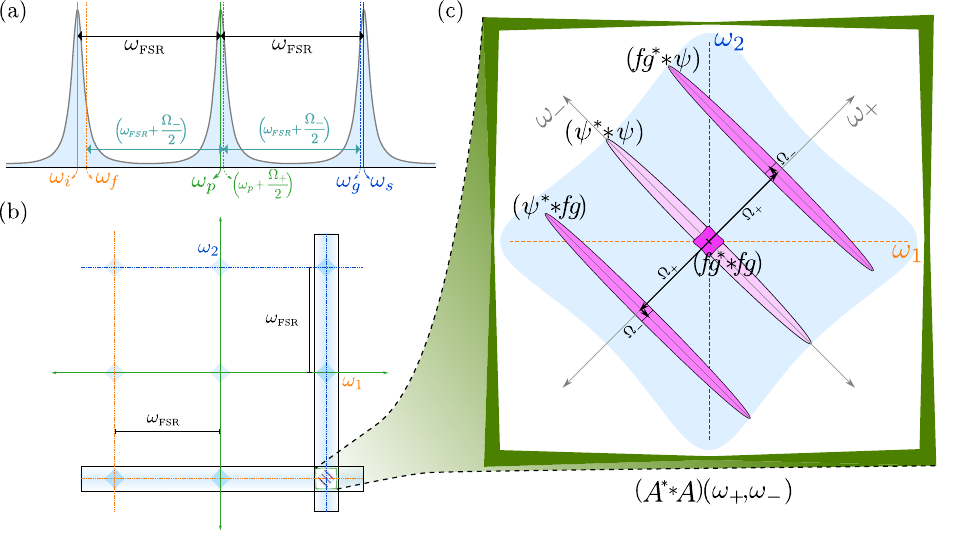}}
\caption{(a) Diagram of principal frequencies used in dual-heterodyne measurement relative to the transmission bands of a spontaneous four wave mixing (SFWM) Microring Resonator (MRR). Here, the local oscillator frequencies, $\omega_{f}$ and $\omega_{g}$, are chosen such that $\omega_{f} + \omega_{g} =2\;(\omega_{p}+\Omega_{+}/2)$ and $\omega_{g} - \omega_{f} = 2\;(\omega_\text{FSR}+\Omega_{-}/2)$, while the signal and idler $\omega_{s}$ and $\omega_{i}$ resonances are centered at $\Omega_{\pm}=0$. (b) Two-dimensional plot where shaded blue rectangles convey the passbands of the signal and idler filters centered on $\omega_{s}$ and $\omega_{i}$. (c) Zoomed in depiction of the joint passband signal. The dual heterodyne measurement signal $(A^{*}\ast A)(\omega_{+},\omega_{-})$ is seen to contain autocorrelation terms centered at zero frequency and cross-correlation terms oscillating at $\pm(\Omega_{+},\Omega_{-})$. The aspect ratio, which may be of order $10^{9}$ in our system,  has been greatly reduced for ease of visibility and illustrates a natural basis for decomposing this spectrum. The frequency content in proximity to $\Omega_+$ is used to estimate $\sigma(\omega_{+})$ in the entropic witness Eq.~\eqref{eq:gaussent}}\label{DualHeterodyne}.
\end{figure*}

Measurement manifests as a coincidence rate over time, $R_{c}(t_{1},t_{2})$, between the modes $\hat{a}$ and $\hat{b}$. It is represented as
\begin{align}
R_{c}(t_{1}&,t_{2})=\langle \Psi| \hat{a}^{\dagger}(t_{1})\hat{b}^{\dagger}(t_{2})\hat{b}(t_{2})\hat{a}(t_{1})|\Psi\rangle,\\
&=\langle\text{vac}| \hat{T}^{\dagger}\hat{a}^{\dagger}(t_{1})\hat{b}^{\dagger}(t_{2})\hat{b}(t_{2})\hat{a}(t_{1})\hat{T}|\text{vac}\rangle, \nn
\end{align}
where operator transformations and vacuum expectation of the resulting observable constitutes the calculation. In doing so, we obtain the coincidence count rate as the magnitude square of an amplitude $\tilde{A}(t_{1},t_{2})$:
\begin{align}\label{DHCoincSimple}
R_{c}(t_{1}\!,t_{2}\!)&\approx\!\! \Big|\alpha\beta e^{2i\theta}\! \tilde{f}(t_{1})\tilde{g}(t_{2}) \!+\!r \tilde{\psi}(t_{1}\!,t_{2}\!)\Big|^{2}\!\!\!\!=\!\!|\!\tilde{A}(t_{1},\!t_{2}\!)|^{2}
\end{align}
where $\theta$ is introduced to absorb quasi-constant phases that are present (such as fiber drift between the different paths in the apparatus). 

The rotated time and frequency coordinates, established in Eq.~\eqref{eq:rotatedomegat}, satisfy the identity $\omega_{1}t_{1}+\omega_{2}t_{2}=\omega_{+}t_{+}+\omega_{-}t_{-}$, allowing us to represent the coincidence rate in the frequency domain as
\begin{align}\label{Autocorr}
\tilde{R}_{c}&(\omega_+,\omega_-) = \big(A^{*}\ast A\big)(\omega_+,\omega_-)\\
&= \underbrace{|\alpha\beta|^{2}((fg)^{*}\!\ast\!(fg)) + |r|^{2}(\psi^{*}\!\ast\!\psi)}_{\text{centered at zero}}\nn\\
&\;+ \Big(\underbrace{\alpha\beta  re^{-2i\theta}\,(\psi\!\ast\!(fg)^{*}\!)}_{\text{centered at }(\Omega_+,\Omega_-)} + \underbrace{\alpha^{*}\beta^{*}  re^{2i\theta}\,(\psi^{*}\!\ast\!(fg)\!)}_{\text{centered at }(-\Omega_+,-\Omega_-)}\Big),\nn
\end{align}
which we illustrate in Fig.~\ref{DualHeterodyne}.

This expression breaks into two annotated sets of terms. The first set is composed of convolutions of functions with their own complex conjugates, which leaves them centered at zero frequency. For similar reasons, the second set is a cross-correlation of $\psi$ and the local-oscillator amplitudes, placing the resulting spectrum at beat frequencies $\pm (\Omega_{+},\Omega_{-})$. Here, both positive and negative frequency contributions arise due to the real component being evaluated. 

One may parametrize the beat frequencies, $\Omega_\pm$, in a predictable way by implicitly defining the local oscillator center frequencies, $\omega_{f}$ and $\omega_{g}$, to be
\begin{subequations}\label{OmegaPlusMinusDefs}
\begin{align}
\omega_{g}+\omega_{f} &= 2\omega_{p} + \Omega_{+}, \\
\omega_{g}-\omega_{f} &= 2\omega_{\text{FSR}} + \Omega_{-},
\end{align}
\end{subequations}
for pump center frequency $\omega_p$, and biphoton FSR, $\omega_\text{FSR}$. 

Choosing $\Omega_+$ to be large compared to its width, isolates its spectra from the components centered at $-\Omega_+$ and zero frequency such that direct recovery of the complex amplitude is possible. Furthermore, in the regime where $f$ and $g$ are approximately delta functions in frequency, so that $\psi\ast\!(fg)^{*}\!\approx \psi$, the beat spectrum approximates the biphoton spectrum. In this ideal limit, the role of dual-heterodyning is to merely shift the biphoton spectrum into a frequency range that is directly observable on detectors. 

Given the form of $\tilde{R}_{c}(\omega_+,\omega_-)$, our focus now moves towards extracting the statistics in $\omega_{+}$ needed for the entanglement witnesses of Eq.~\eqref{EntEst}. The measured rate $\tilde{R}_{c}(\omega_{+},\omega_{-})$ and its resulting distribution is multivariate, but can be assumed to be separable. In particular, the pump statistics do not affect the biphotons' behavior in the $\omega_{-}$ direction, and any other aspects of the system that do depend on $\omega_{+}$ are approximately constant over this bandwidth.

\begin{figure}[t]
\includegraphics[width=\columnwidth]{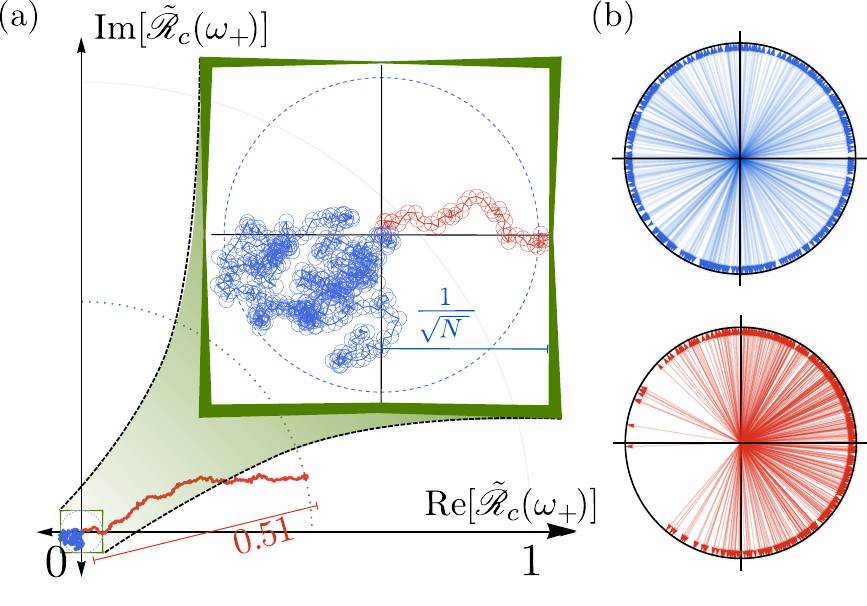}
\caption{Phasor representation of the discrete fourier transform (DFT) $\tilde{\mathscr{R}}_{c}(\omega_{+})=\frac{1}{N}\sum_{j}e^{-i\omega_{+}t_{+j}}$, where $t_{+j}$ are the time tags from a simulated Poisson source of visibility $97.5\%$ and central frequency $\omega_{0}$. Here, colors represent the queried frequencies, $\omega_+$, where red is at $\omega_{0}$, and blue is detuned far away. (a) Visualizes the accumulated DFT amplitude. Detuned frequencies approximate a random walk with $N$ steps as illustrated by the dotted circle at radius $1/\sqrt{N}$. (b) Distribution of phasor angles $\theta_j=\omega t_{+j}$ from simulated data at queried frequencies.}\label{RandomWalkPlotExample}
\end{figure}

In fact, using three relations, we can conservatively estimate $h(\omega_{+})$ of the biphotons for our entanglement bound using the standard deviation $\sigma(\omega_{+})$ from our signal proportional to $(\psi\ast (fg)^{*})$.
First, by treating the amplitudes as probability densities, the value we obtain for $\sigma(\omega_{+})$ from the normalized distribution $(\psi\ast (fg)^{*})$ defines a maximum possible entropy for that distribution. Second, the entropy of the distribution from $(\psi\ast (fg)^{*})$ is itself greater than or equal to the entropy of the corresponding distribution from $(\psi)$ because convolution between two distributions cannot decrease entropy. Third and finally, the entropy of the distribution from $(\psi)$ is itself an upper limit to the entropy of the distribution from $(|\psi|^{2})$ because the probability distribution from $(\psi)$ is majorized by (i.e., is more mixed than) the distribution from $(|\psi|^{2})$. From this, we obtain a maximum possible value for $h(\omega_{+})$ for the underlying biphoton statistics given our knowledge of $\sigma(\omega_{+})$ obtained from the frequency peak in our data (obtained from normalizing $(\psi\ast (fg)^{*})(\omega_{+},\omega_{-})$). Once we have an upper limit for $h(\omega_{+})$ of the underlying biphoton statistics, we can obtain a minimum value for $\mathcal{E}_{F}$ with our entanglement quantification bound Eq.~\eqref{EntEst}. 

A more precise derivation of the state operator, $\hat{T}$, may be found in Appendix~\ref{HeterodynetheorySection}, while Appendix \ref{AppMajorization} expands upon the majorization relation. Finally, we bolster the arguments of separability by direct measurement, finding no significant deviations, as shown in Fig.~\ref{TimeStabilitySample} of Appendix \ref{app:sep}.

\section{Experimental Setup and results}\label{ExpResultsSection}

\begin{figure}[t]
\includegraphics[width=\columnwidth]{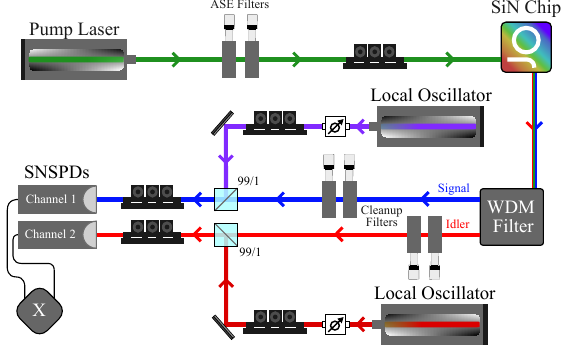}
\caption{Diagram of optical portion of experimental setup for dual-heterodyne measurement of biphotons.}\label{ExpDiagram}
\end{figure}

A simplified diagram of our optical setup is provided in Fig.~\ref{ExpDiagram}. Here, a photon source based on spontaneous four wave mixing (SFWM) in a silicon nitride (SiN) micro-ring resonator (MRR) is pumped by a CW laser (NewFocus Velocity-6300) centered around a resonance at $1560.882$ nm and stabilized to a frequency comb with an offset of $40$ MHz. The SFWM photons are generated at neighboring resonances $\approx\pm800$ GHz from the pump. A fiber couples the generated photons and residual pump light off the chip, where a filter cascade is used to demultiplex the light into three channels and remove the pump photons with greater than $110$ dB extinction. 

The two local oscillator (LO) lasers (Toptica CTL 1550) are locked relative to the pump laser's frequency by placing them an equal number of comb lines on either side of the pump. In particular, they are locked at $40$ and $45$ MHz offsets, respectively. Interference with the generated photons is ensured by placing them within the signal and idler resonances. Such a choice leaves $\Omega_-$ from Eq.~\eqref{OmegaPlusMinusDefs} unspecified while their offset frequencies used in phase locking determines $\Omega_+/2\pi=5$ MHz to sub-hertz precision. 

The LO lasers are attenuated and combined with their respective channels via 99:1 combiners. After compensating for polarization, they approximate the role of tunable displacements yielding the final state shown in  Eq.~\eqref{StateSimplified}.

Single photon events are measured via SNSPDs (PhotonSpot) and subsequently time-stamped (Swabian Time Tagger X) down to $1$ ps resolution.

\begin{figure*}[t]
\includegraphics[width=0.95\linewidth]{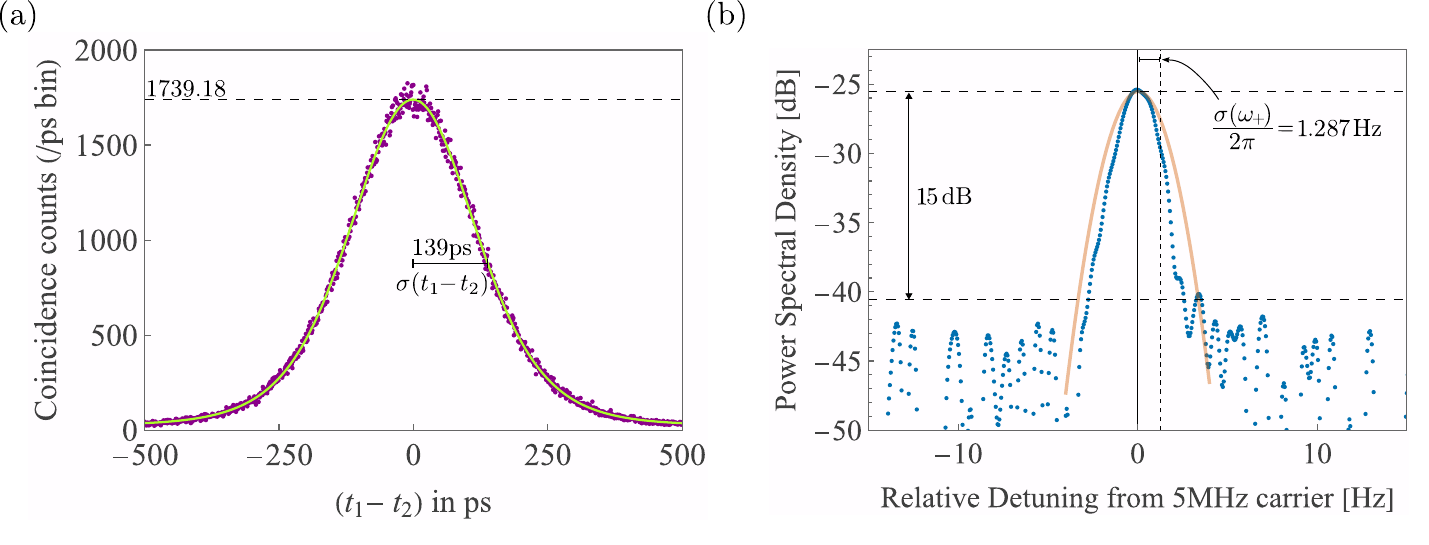}
\caption{Data used to bound estimated entanglement of formation as introduced in Eq.~\eqref{eq:gaussent}. (a) Histogram over relative time of biphoton arrival recorded at $1$ ps bin resolution. The data was acquired over a period of $1500$ seconds with local oscillators turned off, resulting in an average rate of $407$ ccps. An accidental background of $\sim\!17$ ccps is extracted through a normal-Laplace fit (light green curve) with estimate of $\sigma(t_1-t_2)$ provided in the plot.
(b) Semilog plot of obtained values for $|\tilde{R}_{c}(\omega_{+})|^{2}$. Local oscillators are detuned to produce a beat at $\Omega_+/2\pi=5$ MHz and attenuated to provide $90$\% of the total singles counts per channel, resulting in $\sim\!1147$ ccps over $600$ seconds. Fiber drift artifacts are avoided by incoherently combining $K$ blocks of $1$ second. The average ccps and block duration gives $n$ coincidence counts per block leading to an estimate of $\approx\!1/(n\sqrt{K})=-44.5$ dB to the random background. Finally, a conservative estimate to $\sigma(\omega_+)$ is obtained through a Gaussian fit to $|\tilde{R}_{c}(\omega_{+})|$, which is plotted as the orange curve and seen to enclose the data $|\tilde{R}_{c}(\omega_{+})|^{2}$.
}
\label{Beat_subplot}
\end{figure*}

Estimation of the $t_-$ statistics is directly performed through traditional coincidence counting. As illustrated in Fig.~\ref{Beat_subplot}a, we obtain a value for $\sigma(t_{1}-t_{2})$ of $139\pm0.6$ ps. We utilized normal-Laplace fits, consistent with the statistics of resonator-based sources \cite{vernon2017truly}, and estimate a source FWHM of $2\lambda=25.4$ GHz blurred by a detection jitter of $83.819$ ps.

The nature of CW pumping results in a continuous stream of events for both channels involved. Choosing a window size of $1$ ns, we use correlation in the $t_-$ direction to identify the coincidence count pairs, $\{t_{+i},t_{-i}\}$. As explained in Section \ref{SectionApparatus}, the distribution is approximately separable in the $t_\pm$ basis, allowing us to perform a discrete Fourier transform on the $t_+$ time tags, conveyed in Fig.~\ref{RandomWalkPlotExample}.

Although a common frequency reference exists through the frequency comb, the relative optical paths are not actively stabilized (cf. $\theta$ from Eq.~\eqref{DHCoincSimple}), and we estimate their drift at around $2.3$ rad/s. We process the time tags in $T=1$ second blocks which avoids the impact of this phase drift from averaging the signal to zero. Furthermore, the blocks are incoherently combined (as discussed in Appendix \ref{AppIncoherentCombination}), which avoids overestimating the linewidth of our tone. Ultimately, this phase drift, along with the $2\pi/T$ resolution from our block sampling serve to further broaden our estimated width.

The aggregated power spectral density, $|\tilde{R}_{c}(\omega_{+})|^{2}$ is plotted in Fig.~\ref{Beat_subplot}b, and we find a pronounced peak at $\approx\!15$ dB above the background. The parabolic shape of the central peak on a semi-log plot implies both $|\tilde{R}_{c}(\omega_{+})|^{2}$ and $|\tilde{R}_{c}(\omega_{+})|$ are well-described by Gaussian functions. As motivated in Section~\ref{SectionApparatus}, fitting the magnitude $|\tilde{R}_{c}(\omega_{+})|$ to a gaussian gives our conservative estimation for the standard deviation $\sigma(\omega_{+})/2\pi\approx 1.287\pm0.014$ Hz. This, together with our time width $\sigma(t_{1}-t_{2})\approx 139\pm0.6$ ps, through our quantitative entanglement bound \eqref{EntEst}, gives us the following minimum value for the entanglement of formation: 
\begin{equation}
\mathcal{E}_{F}\geq 28.28\pm0.02\;\text{ebits per pair.}
\end{equation}

If we instead use the raw histogram of $t_{1}-t_{2}$ to obtain a lower limit for $h(t_{1}-t_{2})$ (assuming zero probability outside the window), we get $h(t_{1}-t_{2})\geq -30.065\pm0.011$ bits, which with the lower limit of $h(\omega_{1}+\omega_{2})\approx 5.06$ bits, yields an entanglement of formation $\mathcal{E}_{F}$ greater than $27.65$ ebits. Either value exceeds multiple times the previous record \cite{schneeloch2019quantifying}, and because the entanglement of formation is a logarithmic measure, this also sets a new record for certified Schmidt rank (here, above $211$ million) \cite{RevModPhys.81.865}.

For a more detailed experimental diagram showing clock synchronization and other hardware, see Appendix \ref{ExpDiagramFull}.
Details regarding system calibration, initialization, and frequency comb locking are expanded upon in Appendix~\ref{CalibrationApp}. For more discussion on the normal-Laplace distribution, see Appendix \ref{AppNormalLaplace}. Finally, Appendix~\ref{AppPhaseDrift} provides discussion about how phase drift was estimated.

\section{Discussion}\label{LimitsDiscussion}
In classical nonlinear optics, energy conservation is effectively absolute, as can be shown in the power series expansion of the nonlinear polarization response to the applied fields (see Appendix \ref{AppConservation} for details). Experimentally, the \emph{mean} degree of energy conservation of classical sum/difference frequency generation has been verified to an incredible accuracy of $1$ part in $1.5\times10^{20}$ \cite{Zimmermann:04}. However, the \emph{uncertainty} to this degree of energy conservation is a product of the quantum photon pair generation process itself. 

While SPDC and SFWM are modeled quantum mechanically by interacting quantum electromagnetic fields propagating through a classical medium, a fuller description may involve material processes that imbue the biphoton with a natural linewidth independent of the physics already discussed. With the resolution afforded by dual-heterodyne measurement, we can meaningfully probe these limits experimentally. Indeed, we have experimentally bounded the \emph{uncertainty} in energy conservation in SFWM to a precision of $1.287$ Hz out of $192$ THz, or about one part in $1.4\times10^{14}$. 

For at least the last two decades \cite{PhysRevA.73.031801}, it has been well-established theoretically that there is a large amount of energy-time entanglement to be had from nonlinear optical sources. There is also indirect experimental evidence of this \cite{kwon2009coherence} in that no significant disagreement has been observed between the coherence properties of the generated biphotons, and that of the pump photons annihilated to create them.

When resolving the energy correlations in entangled photon pairs through coincidence counting, one rapidly approaches a hard limit of illumination. In practice, detection rates are limited to the order of $10^{7}$ events per second. Na\"ively measuring each of the $327$ million distinct outcomes per photon of our state would require impractically long acquisition times. In the absence of loss, the flux corresponding to a single outcome in this space would be around two biphotons per minute. This challenge is wholly independent of the even larger technological impasse of separating the biphotons into frequency bins without losing or rejecting counts. Leveraging every biphoton in its measurements, our dual heterodyne technique fully avoids this issue.

Our certified entanglement of formation of at least $28.28\pm 0.02$ ebits in the energy-time domain is directly comparable to the records of $7.11$ ebits in the spatial domain \cite{schneeloch2019quantifying}, $4.1$ ebits in discretized energy-time bases \cite{Martin2017Quantifying}, $3.0$ from time-energy steering \cite{Chang2023TimeEnergySteering}, and $1.89$ in a biphoton frequency comb \cite{Chang2021BiphotonComb}, since all derive from correlation bounds of the same family as Eq.~\eqref{EntEst}. The approximately six order-of-magnitude improvement of our result (in linear dimension) over prior demonstrations stems from utilizing a method which has an exceptionally high resolution without having a bounded range.
\\

\section{Conclusion}\label{ConclusionSection}
Mixing each half of a biphoton with its own comb-locked tuneable laser converts the biphoton's frequency-sum distribution into a radio-frequency beat in the coincidence counting statistics. We measured a conservative value of $\sigma(\omega_{1}+\omega_{2})/2\pi= 1.287\pm0.014$ Hz, nearly nine orders of magnitude below the bandwidth of each photon individually. Together with our coincidence counting width of $\sigma(t_{1}-t_{2})=139\pm 0.57$ ps, we certify at least $28.28\pm0.02$ ebits of energy-time entanglement per photon pair, far beyond previous records.

Dual-heterodyne measurement is not specific to entanglement certification.
In essence, it is comb-referenced spectroscopy applicable to any two-photon state, with resolutions set by laser linewidths rather than by filters or detectors, and statistics set by total counts rather than by count rate. Beyond quantum metrology, this style of measurement unlocks the truly high dimensions predicted in these sources to be utilized in future quantum information applications.

\begin{acknowledgments}
We gratefully acknowledge support from the Air Force Office of Scientific Research. This work was funded in part by the Air Force Research Laboratory (AFRL) under contract \#FA8750-26-C-B045. Special thanks goes to Nicholas Barton, who created the software necessary to interface with our SNSPD (photon detectors). The views expressed are those of the authors and do not reflect the official guidance or position of the United States Government, the Department of Defense or of the United States Air Force. The appearance of external hyperlinks does not constitute endorsement by the United States Department of Defense (DoD) of the linked websites, or of the information, products, or services contained therein. The DoD does not exercise any editorial, security, or other control over the information you may find at these locations.
\end{acknowledgments}

\bibliography{EPRbib16}

\appendix
\widetext
\newpage
\section{Entanglement from correlations}\label{AppEntCorr}
Given a pure quantum state of two parties, all correlations are identifiable as entanglement \footnote{For mixed states of two parties $A$ and $B$, the amount of correlations needed to demonstrate entanglement is captured in the entanglement-correlation relation \cite{schneeloch2023negativity}. Where the quantum joint entropy $S(AB)$ characterizes its mixedness; and the classical mutual information $H(X_{A}\!:\!X_{B})$ captures the measured correlations between observables $\hat{X}_{A}$ and $\hat{X}_{B}$; and the entanglement of formation $\mathcal{E}_{F}$ measures the entanglement between $A$ and $B$; the relation is given by $H(X_{A}\!:\!X_{B})-S(AB)\leq \mathcal{E}_{F}$.}. It is only when we include mixed states that classical correlations can be described. However, classical correlations are limited in a way that quantum correlations are not. 

\begin{figure}[t]
\includegraphics[width=0.45\columnwidth]{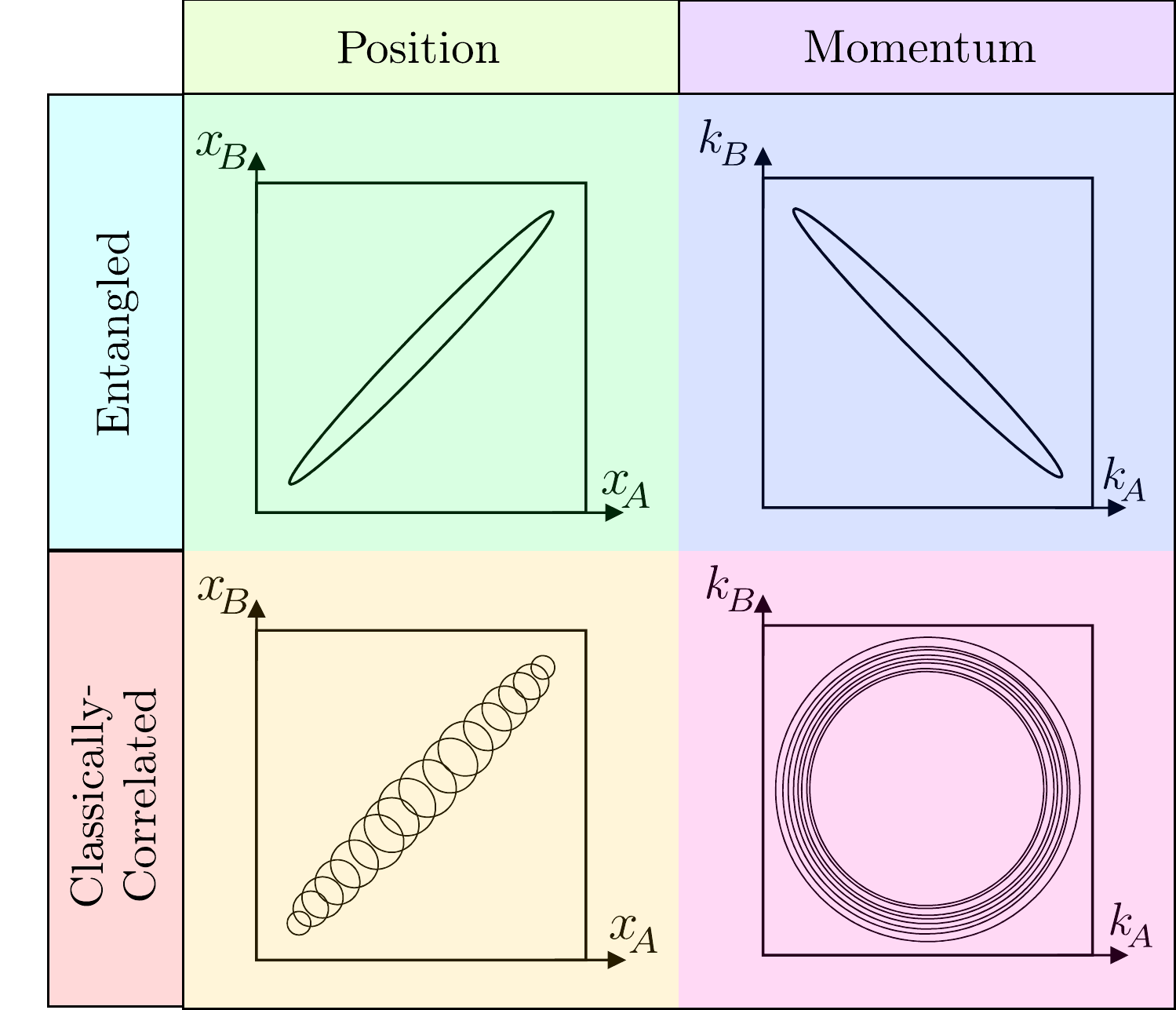}
\caption{Diagram of differing classical vs quantum correlations in position $x$ and conjugate momentum $k=p/\hbar$. Large widths in position transform to small widths in momentum, and vise versa. For the entangled pure state whose distribution comes from a single wavefunction, strong correlations from its relatively narrow width in $(x_{A}-x_{B})$) transform into strong correlations in momentum (with relatively narrow width in $(k_{A}+k_{B})$). For a classically correlated distribution (depicted as a distribution of small circles), their component wavefunctions are narrow in all directions in position, and therefore broad in all directions in momentum. }\label{DiagonalCorrelationExample}
\end{figure}

A classically-correlated mixed state of two parties $A$ and $B$ is describable by a weighted sum of different uncorrelated product states, giving rise to a joint density matrix $\hat{\rho}_{AB}$ of the form:
\begin{equation}
\hat{\rho}_{AB}=\sum_{i}p_{i}(\hat{\rho}_{Ai}\otimes \hat{\rho}_{Bi}),
\end{equation}
where the individual products may be  of pure states (see lower left of Fig.~\ref{DiagonalCorrelationExample}). Meanwhile, measuring in a conjugate pair of observables reveals only a small degree of correlation and large uncertainty due to their incoherent addition (see lower right of Fig.~\ref{DiagonalCorrelationExample}).

For a pure wavefunction with entanglement, strong correlations in one pair of observables can be coherently transformed to strong correlations in the conjugate pair (top left to top right of Fig.~\ref{DiagonalCorrelationExample}). When the total of these correlations is beyond what is possible classically, we witness entanglement. Indeed, with the bounds developed in \cite{SchneelochPra2018}, we place a minimum value to the Entanglement of Formation $\mathcal{E}_{F}(\hat{\rho}_{AB})$ between pairs of entangled photons. Under local operations and classical communication (LOCC), entangled states cannot be created without some other entanglement as a resource. Using the ebit (i.e., a two-qubit Bell state) as a standard unit of this resource, $\mathcal{E}_{F}$ quantifies the number of ebits needed (on average) to synthesize copies of a given entangled state $\hat{\rho}_{AB}$. 

For energy in terms of frequency $\omega\!=\!E/\hbar$ and time denoted by $t$, the following lower bounds are given:
\begin{subequations}\label{EntQuant}
\begin{align}
\mathcal{E}_{F}&\geq \max\{0,\log_{2}(2\pi) - h(t_{1}|t_{2}) - h(\omega_{1}|\omega_{2})\},\\&\geq \max\{0,\log_{2}(2\pi) - h(t_{1}-t_{2}) - h(\omega_{1}+\omega_{2})\},
\\
&\geq \max\{0,-\log_{2}\left(e \sigma(t_{1}-t_{2})\sigma(\omega_{1}+\omega_{2})\right)\}.\label{EntEst2}
\end{align}
\end{subequations}
where $h(x)$ is the continuous Shannon entropy \cite{Cover2006} of random variable $x$, and $\sigma(x)$ is its standard deviation.

This series \eqref{EntQuant} of bounds to $\mathcal{E}_{F}$ in descending order comes from straightforward relations in information theory \cite{Cover2006} (such as that $h(t_{1}|t_{2})\leq h(t_{1}-t_{2})$, and that $h(t_{1}-t_{2})\leq (1/2)\log(2\pi e \sigma^{2}(t_{1}-t_{2}))$. 

\emph{Note:} A related tighter entanglement witness \cite{WalbornSepCrit2009} exists where one can witness the presence of entanglement (but not quantify it) whenever $\sigma(t_{1}-t_{2})\sigma(\omega_{1}+\omega_{2})<1$. As this product decreases below $1/e$ or about $0.368$, the quantitative witness Eq.~\eqref{EntEst} begins to take effect. 
\newpage

\section{Background: Quantum Optics of Dual Heterodyne measurement system}\label{HeterodynetheorySection}
In this appendix, we develop the theory behind the dual - heterodyne measurement technique we use to obtain elements of the biphoton frequency spectrum. To acquaint ourselves with the formalism, we begin by showing how heterodyne measurement works in the single-party case to characterize a weak coherent state using an independent calibrated local oscillator. Once familiarized, we lay out the theory for the complete dual-heterodyne measurement system, and show how this may be simplified to the results shown in the main body of this paper. In both cases, heterodyning allows one to access information at optical frequencies by down-mixing them to the RF band, whose frequencies are of the order of the \emph{difference} between the optical frequency content being measured, and the optical frequencies of the local oscillator lasers.

For an analogous approach developed to measure the spectral properties of single photons, see \cite{wang2025high}.

\subsection{Heterodyne measurement formalism: Single-mode case of a weak coherent state}\label{Section1a}
Let us consider the case where we have a pair of different coherent states incident on respective input ports of a $\kappa/(1-\kappa)$ beamsplitter (the $50/50$ case being $\kappa\rightarrow 0.5$), and we seek to compute the intensity $I(t)$ exiting one output of the beamsplitter, where interference occurs due to the overlap of multiple fields. See Fig.~\ref{BeamsplitterDiagram} for diagram.

The initial state of the (input) field can be written as a product of a known coherent state wavepacket with magnitude $\alpha$ and spectral amplitude $f(\omega)$ on input mode $\hat{a}$ (our local oscillator), and a different coherent state wavepacket with magnitude $\beta$, spectral amplitude $g(\omega)$ incident on mode $\hat{b}$ (our signal to be measured). Where coherent states can be written as coherent displacements of the vacuum state, the initial state of our field $|\Psi\rangle_{0}$ is given as:

\begin{figure}[ht]
\centerline{\includegraphics[width=0.5\linewidth]{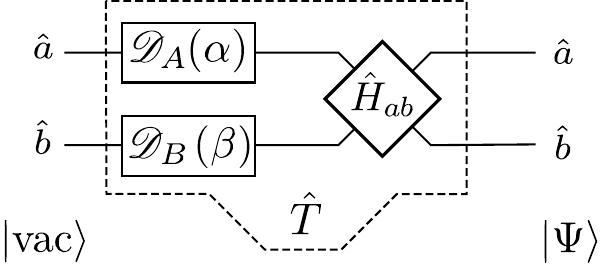}}
\caption{Diagram showing action of coherent state displacements $\mathscr{D}_{A}(\alpha)$ and $\mathscr{D}_{B}(\beta)$ and beamsplitter (i.e., Hadamard) matrix $\hat{H}_{ab}$ on pair of optical modes to yield a final state $|\Psi\rangle$ from the initial vacuum state $|\text{vac}\rangle$. The overall action from $|\text{vac}\rangle$ to $|\Psi\rangle$ may be given by transformation matrix $\hat{T}$.}\label{BeamsplitterDiagram}
\end{figure}

\begin{equation}
|\Psi\rangle_{0}=\mathscr{D}_{A}(\alpha)\mathscr{D}_{B}(\beta)|0,0\rangle,
\end{equation}

Where $\mathscr{D}_{A}(\alpha)$ is the coherent state displacement operator of value $\alpha$, of wavepacket mode $\hat{A}$, such that:
\begin{subequations}
\begin{align}
\hat{A}&=\int\! d\omega f^{*}(\omega)\hat{a}(\omega),\\
\mathscr{D}_{A}(\alpha)&=e^{(\alpha\hat{A}^{\dagger}-\alpha^{*}\hat{A})}.
\end{align}
\end{subequations}
Applying these displacements to the mode operator at a single frequency $\hat{a}(\omega_{1})$, we obtain:
\begin{equation}
\mathscr{D}_{A}^{\dagger}(\alpha)\hat{a}(\omega_{1})\mathscr{D}_{A}(\alpha)=\hat{a}(\omega_{1})+\alpha f(\omega_{1}).
\end{equation}
Similarly, we define $\mathscr{D}_{B}(\beta)$ as the coherent state displacement operator of value $\beta$, of wavepacket mode $\hat{B}$, such that:
\begin{align}
\hat{B}&=\int \!d\omega g^{*}(\omega)\hat{b}(\omega),\\
\mathscr{D}_{B}(\beta)&=e^{(\beta\hat{B}^{\dagger}-\beta^{*}\hat{B})}.
\end{align}

The action of the generalized beamsplitter can be described as a generalized Hadamard transformation $\hat{H}_{ab}$ between modes $\hat{a}$ and $\hat{b}$:
\begin{subequations}
\begin{align}
\hat{H}_{ab}^{\dagger}\hat{a}(\omega)\hat{H}_{ab}&=\sqrt{\kappa}\;e^{-i\phi}\hat{a}(\omega) + \sqrt{1-\kappa}\;\hat{b}(\omega),\\
\hat{H}_{ab}^{\dagger}\hat{b}(\omega)\hat{H}_{ab}&=\sqrt{1-\kappa}\;\hat{a}(\omega) - \sqrt{\kappa}\;e^{i\phi} \hat{b}(\omega).
\end{align}
\end{subequations}
Here, $\kappa$ is the general transmission coefficient (taken between $0$ and $1$), and $\phi$ is the difference between the phase imparted by transmission, and the phase imparted by reflection. For a standard $50/50$ beamsplitter, $\kappa\rightarrow 1/2$ and $\phi\rightarrow \pi/2$ (where this transmission matrix would be multiplied by a global phase factor of $i$ to obtain the standard form seen in \cite{loudon2000quantum}).

After the beamsplitter (using the same labels for the transmitted modes), we obtain the final state:
\begin{equation}
|\Psi\rangle_{f}=\hat{H}_{ab}\mathscr{D}_{A}(\alpha)\mathscr{D}_{B}(\beta)|0,0\rangle = \hat{T}|0,0\rangle,
\end{equation}
where all of the individual transformations can be lumped together as a total transformation $\hat{T}$ for later convenience.

The light exiting port $\hat{a}$ may be detected such that the signal we analyze is proportional to the light's intensity, which is in turn, proportional to the number of photons incident on the detector per unit time. Let us compute the average number of photons hitting output port $\hat{a}$ at a given time $t$ (denoted $I_{a}(t)$). Expressing this in terms of frequency modes, we have:
\begin{equation}
\langle\hat{a}^{\dagger}(t)\hat{a}(t)\rangle=\frac{1}{2\pi}\int d\omega_{0}d\omega_{1}\langle\hat{a}^{\dagger}(\omega_{0})\hat{a}(\omega_{1})\rangle e^{-i(\omega_{0}-\omega_{1})t}.
\end{equation}

Where $\langle\hat{a}^{\dagger}(\omega_{0})\hat{a}(\omega_{1})\rangle$ is short for $\langle \Psi_{f}|\hat{a}^{\dagger}(\omega_{0})\hat{a}(\omega_{1})|\Psi_{f}\rangle$,
we compute $\langle\hat{a}^{\dagger}(\omega_{0})\hat{a}(\omega_{1})\rangle$ piece by piece:
\begin{align}
        \hat{a}(\omega_{1})|\Psi\rangle_{f}&=\hat{a}(\omega_{1})\hat{T}|0,0\rangle,\\
        &=\hat{T}\Big(\hat{T}^{\dagger}\hat{a}(\omega_{1})\hat{T}\Big)|0,0\rangle,\nn\\
        &=\hat{T}\Big(\sqrt{\kappa}e^{-i\phi}\alpha f(\omega_{1}) + \sqrt{1-\kappa}\;\beta g(\omega_{1})\Big)|0,0\rangle,\nn\\
         &=\Big(\sqrt{\kappa}e^{-i\phi}\alpha f(\omega_{1}) + \sqrt{1-\kappa}\;\beta g(\omega_{1})\Big)|0,0\rangle.\nn
\end{align}
From this, we can obtain:
\begin{align}
\langle\Psi_{f}&|\hat{a}^{\dagger}(\omega_{0})\hat{a}(\omega_{1})|\Psi\rangle_{f}=\\
&=\Big(\alpha^{*}\sqrt{\kappa}e^{i\phi}f^{*}(\omega_{0})+\beta^{*}\sqrt{1-\kappa}g^{*}(\omega_{0})\Big)\Big(\alpha \sqrt{\kappa}e^{-i\phi}f(\omega_{1})+\beta\sqrt{1-\kappa\;} g(\omega_{1})\Big),\nn
\end{align}
and then compute $\langle\hat{a}^{\dagger}(t)\hat{a}(t)\rangle$:
\begin{align}
I_{a}(t)=\langle\hat{a}^{\dagger}&(t)\hat{a}(t)\rangle=\Big|\alpha\sqrt{\kappa}e^{-i\phi} \tilde{f}(t)+\sqrt{1-\kappa\;}\beta \tilde{g}(t)\Big|^{2},\\
       &=\Big(|\alpha|^{2}\kappa|\tilde{f}(t)|^{2}+|\beta|^{2}(1-\kappa)|\tilde{g}(t)|^{2} + 2 \text{Re}[\alpha^{*}\beta\sqrt{\kappa(1-\kappa)}e^{i\phi} \tilde{f}^{*}(t)\tilde{g}(t)]\Big).\nn
\end{align}

Having computed the intensity $I_{a}(t)$, we gain more insight upon looking at its frequency spectrum.
\begin{align}
&\tilde{I}_{a}(\omega)=\frac{1}{\sqrt{2\pi}}\!\!\int\!\! dt I_{a}(t) e^{-i\omega t},\\
&=\frac{1}{\sqrt{2\pi}}\!\Big(\!|\alpha|^{2}\kappa(f^{*}\!\!\ast f)(\omega)\!+\!|\beta|^{2}(1-\kappa)(g^{*}\!\!\ast g)(\omega)+\nn\\
&\qquad\qquad+\alpha^{*}\beta\sqrt{\kappa(1-\kappa)}e^{-i\phi}(f^{*}\!\!\!\ast g)(\omega)+\alpha\beta^{*}\sqrt{\kappa(1-\kappa)}e^{i\phi}(f\ast g^{*})(\omega)\Big),\nn
\end{align}
Here, we see that we may maximize the visibility of our beat signal (i.e., the portion dependent on the product of $f(\omega)$ and $g(\omega$)) by tuning $\alpha$ and $\beta$ relative to $\kappa$.

\begin{figure}[t]
\centerline{\includegraphics[width=0.5\linewidth]{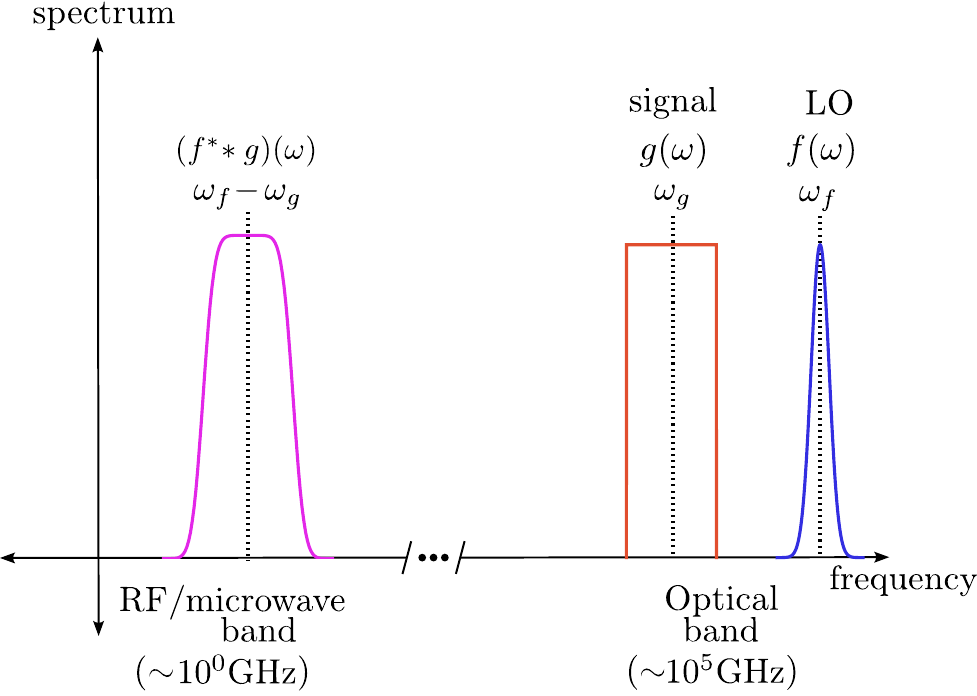}}
\caption{Diagram showing example spectra of gaussian local oscillator $f(\omega)$, top-hat signal $g(\omega)$, and resulting convolution $(f^{*}\!\ast g)(\omega)$ from heterodyne measurement. The frequency range of the obtained convolution is only based on the difference between the frequencies of $f(\omega)$ and $g(\omega)$, shifting optical-band signals into the RF spectrum.}\label{ShiftPlotExample1}
\end{figure}

Note that, as a convolution, $(f^{*}\!\!\ast g)(\omega)$ is centered at the frequency difference $\omega_{f}-\omega_{g}$ where $\omega_{f}$ and $\omega_{g}$ are the central frequencies of $f(\omega)$ and $g(\omega)$, respectively. If we assume that the local oscillator $f(\omega)$ has an exceptionally narrow linewidth, and $g(\omega)$ has a bandwidth less than that of the detector (i.e., less than a few GHz), and that $|\omega_{f}-\omega_{g}|$ is much larger than either individual linewidth (making for distinguishable spectra), then we may use this approach to obtain an accurate image of the unknown coherent state spectrum $g(\omega)$, albeit blurred by an amount from the linewidth of $f(\omega)$ (See Fig.~\ref{ShiftPlotExample1} for diagram). 

An important question arises of how we may measure the unknown signal $g(\omega)$ when its spectrum is much broader than the detector bandwidth. For starters, the effect of finite detector bandwidth on $\tilde{s}(\omega)$ is to multiply it by an efficiency envelope function $\mathscr{E}(\omega)$ (near unity within a range defined by some cutoff frequency, and approaching zero outside this range). Without taking further steps, the effect of the detector bandwidth gives us an image of $(f^{*}\!\!\ast g)(\omega)$ only within a window centered at $\omega_{f}-\omega_{g}$ and with range defined by the detector bandwidth. That said, we may tune the local oscillator central frequency $\omega_{f}$ to shift what portion of $(f^{*}\!\!\ast g)(\omega)$ may be measured. Indeed, we can obtain information about $(f^{*}\!\!\ast g)(\omega)$ within adjacent windows of frequency, and through iteration eventually build up an image of $(f^{*}\!\!\ast g)(\omega)$ as a whole.

\subsection{Dual heterodyne measurement of a two-mode squeezed vacuum}
Having discussed the theory behind the heterodyne measurement of an unknown coherent light pulse with a local oscillator laser, we can explore how a dual-heterodyne approach may be used to characterize an unknown biphoton spectrum. Instead of calculating the total number of photons exiting one port of a system, we will be calculating the total number of coincidence counts associated to a pair of output ports, and examining how the spectral properties of this coincidence histogram can be used to estimate the spectral properties of the underlying biphotons.

Before we lay out our methods of determining the biphoton frequency correlations, we point out that there exist other interfereometric approaches to measure parts of the biphoton amplitude. Indeed, in \cite{PhysRevLett.113.183602}, the authors develop a homodyne measurement technique of the biphoton wavefunction in time on the assumption of a continuous-wave pump and static coincidence counting statistics such that the biphoton wavefunction effectively depends only on the time difference $t_{1}-t_{2}$. Unlike this homodyne measurement technique, our dual heterodyne measurement does not require this assumption, thus allowing us to directly probe $\sigma(\omega_{1}+\omega_{2})$.

\begin{figure}[t]
\centerline{\includegraphics[width=0.45\linewidth]{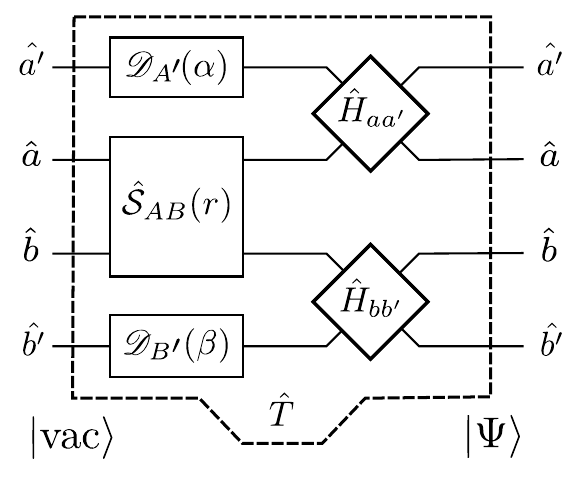}}
\caption{Diagram showing operators acting on a four-mode vacuum state to create the biphoton state mixed with respective local oscillators, illustrating the basic setup behind the dual heterodyne biphoton measurement.}\label{DualHeterodyneDiagram}
\end{figure}

Consider the following system (as described in Fig.~\ref{DualHeterodyneDiagram}). An electromagnetic field distributed over four spatial modes in which the state for two of the modes $\hat{a}$ and $\hat{b}$ is in a two-mode squeezed vacuum (two spatial modes, over many frequencies), and where the other two spatial modes $\hat{a}'$ and $\hat{b}'$ are prepared in coherent state wavepackets, describing local oscillator lasers. We then mix each local oscillator with half of the two-mode squeezed vacuum (applying a generalized beamsplitter to modes $\hat{a}$ and $\hat{a}'$, and another identical beamsplitter to modes $\hat{b}$ and $\hat{b}'$, respectively.
The initial state of the squeezed vacuum may be given by:
\begin{align}
|\Psi\rangle_{AB}&=e^{r\int d\omega_{s}d\omega_{i}\psi(\omega_{s},\omega_{i})\hat{a}^{\dagger}(\omega_{s})\hat{b}^{\dagger}(\omega_{i})}|\text{vac}\rangle,\nn\\
&=e^{r\int d\omega_{s}d\omega_{i}\sum_{k}\sqrt{\lambda_{k}}\Phi_{k}(\omega_{s})\eta_{k}(\omega_{i})\hat{a}^{\dagger}(\omega_{s})\hat{b}^{\dagger}(\omega_{i})}|\text{vac}\rangle,\nn\\
&=e^{r\sum_{k}\sqrt{\lambda_{k}}\int d\omega_{s}d\omega_{i}\Phi_{k}(\omega_{s})\eta_{k}(\omega_{i})\hat{a}^{\dagger}(\omega_{s})\hat{b}^{\dagger}(\omega_{i})}|\text{vac}\rangle,\nn\\
&=e^{r\sum_{k}\sqrt{\lambda_{k}}(\int d\omega_{s}\Phi_{k}(\omega_{s})\hat{a}^{\dagger}(\omega_{s}))(\int d\omega_{i}\eta_{k}(\omega_{i})\hat{b}^{\dagger}(\omega_{i}))}|\text{vac}\rangle,\nn\\
&=e^{\sum_{k}r\sqrt{\lambda_{k}}\hat{A}_{k}^{\dagger}\hat{B}_{k}^{\dagger}}|\text{vac}\rangle,\nn\\
&=\prod_{k}e^{r_{k}\hat{A}_{k}^{\dagger}\hat{B}_{k}^{\dagger}}|\text{vac}\rangle,\nn\\
&=\prod_{k}\hat{\mathcal{S}}_{A_{k}B_{k}}(r_{k})|\text{vac}\rangle.
\end{align}
where $r_{k}\equiv r\sqrt{\lambda_{k}}$; the joint frequency amplitude $\psi(\omega_{1},\omega_{2})$ has the joint frequency center $(\omega_{1c},\omega_{2c})$; and the product of local oscillator amplitudes $f(\omega_{1})g(\omega_{2})$ has joint frequency center $(\omega_{f},\omega_{g})$.

The squeezing operator has the following property:
\begin{align}
\hat{\mathcal{S}}^{\dagger}_{A_{k}B_{k}}&(r_{k})\hat{A}_{k'}\hat{\mathcal{S}}_{A_{k}B_{k}}(r_{k})=\\
&=\left\{
\begin{matrix}
 \hat{A}_{k'} & \text{(if $k\neq k'$)}\\
 \hat{A}_{k}\cosh(r_{k}) + \hat{B}_{k}^{\dagger}\sinh(r_{k}) & \text{(if $k= k'$)}
\end{matrix}
\right\}.\nn
\end{align}

The total state of the field following these beamsplitters is given by:
\begin{equation}
|\Psi\rangle=\hat{H}_{aa'}\hat{H}_{bb'}\hat{\mathcal{S}}_{AB}(r)\mathscr{D}_{A'}(\alpha)\mathscr{D}_{B'}(\beta)|\text{vac}\rangle = \hat{T}|\text{vac}\rangle,
\end{equation}
where $\hat{T}$ serves again as a grouping of the individual operators, not to be confused with the specific instances of $\hat{T}$ used previously.
Here, the squeezing operator $\hat{\mathcal{S}}_{AB}(r)$ is the product of the individual squeezing operators $\hat{S}_{A_{k}B_{k}}(r_{k})$ over all values of $k$. See Fig.~\ref{DualHeterodyneDiagram} for diagram.

Where $\hat{A}_{k}$ is given as a superposition over frequency modes $\hat{a}(\omega)$, we have the following forward and inverse relations:
\begin{subequations}
    \begin{align}
        \hat{A}_{k}&=\int\! d\omega \Phi_{k}^{*}(\omega)\hat{a}(\omega),\\
        \hat{a}(\omega)&=\sum_{m}\Phi_{m}(\omega)\hat{A}_{m}.
    \end{align}
\end{subequations}
With these, we may evaluate the effect that squeezing the wavepacket modes has on the individual frequency modes:
\begin{align}
\hat{\mathcal{S}}_{A_{k}B_{k}}^{\dagger}&(r_{k})\hat{a}(\omega) \hat{\mathcal{S}}_{A_{k}B_{k}}(r_{k})=\\
&=\hat{\mathcal{S}}_{A_{k}B_{k}}^{\dagger}(r_{k})\Big(\sum_{m}\Phi_{m}(\omega)\hat{A}_{m}\Big)\hat{\mathcal{S}}_{A_{k}B_{k}}(r_{k}),\nn\\
&=\hat{a}(\omega)\!+\Phi_{k}(\omega)\Big(\!\hat{A}_{k}(\cosh(r_{k})-1)+\hat{B}^{\dagger}_{k}\sinh(r_{k})\!\Big).\nn
\end{align}

By applying these squeezing operators sequentially, we can then evaluate the effect the overall squeezing operator $\hat{\mathcal{S}}_{AB}(r)$ has on frequency mode $\hat{a}(\omega)$:
\begin{align}
\hat{\mathcal{S}}_{AB}^{\dagger}&(r)\hat{a}(\omega) \hat{\mathcal{S}}_{AB}(r)=\hat{a}(\omega)+\\
&+\sum_{m}\Phi_{m}(\omega)\Big(\hat{A}_{m}(\cosh(r_{m})-1)+\hat{B}^{\dagger}_{m}\sinh(r_{m})\Big).\nn
\end{align}
Similarly, for frequency mode $\hat{b}(\omega)$, we have:
\begin{align}
\hat{\mathcal{S}}_{AB}^{\dagger}&(r)\hat{b}(\omega) \hat{\mathcal{S}}_{AB}(r)=\hat{b}(\omega)+\\
&+\sum_{m}\eta_{m}(\omega)\Big(\hat{B}_{m}(\cosh(r_{m})-1)+\hat{A}^{\dagger}_{m}\sinh(r_{m})\Big).\nn
\end{align}
With these relations given, we may find the coincidence count rate $R_{c}(t_{1},t_{2})$ between modes $\hat{a}$ and $\hat{b}$:
\begin{align}
R_{c}(t_{1}&,t_{2})=\langle \Psi| \hat{a}^{\dagger}(t_{1})\hat{b}^{\dagger}(t_{2})\hat{b}(t_{2})\hat{a}(t_{1})|\Psi\rangle,\\
&=\langle vac|\hat{T}^{\dagger}\hat{a}^{\dagger}(t_{1})\hat{b}^{\dagger}(t_{2})\hat{b}(t_{2})\hat{a}(t_{1})\hat{T}|\text{vac}\rangle\nn
\end{align}

Using multiple instances of $\hat{T}\hat{T}^{\dagger}=\hat{I}$, we can obtain $R_{c}(t_{1},t_{2})$ by evolving $\hat{T}$ over the individual modes:
\begin{align}
R_{c}(t_{1},t_{2})&=\langle vac|(\hat{T}^{\dagger}\hat{a}^{\dagger}(t_{1})\hat{T})(\hat{T}^{\dagger}\hat{b}^{\dagger}(t_{2})\hat{T})(\hat{T}^{\dagger}\hat{b}(t_{2})\hat{T})(\hat{T}^{\dagger}\hat{a}(t_{1})\hat{T})|\text{vac}\rangle,\nn\\
&=\!\int \!\!\frac{d\omega_{0}d\omega_{1}d\omega_{2}d\omega_{3}}{(2\pi)^{2}}\!\langle vac|(\hat{T}^{\dagger}\hat{a}^{\dagger}(\omega_{0})\hat{T})(\hat{T}^{\dagger}\hat{b}^{\dagger}(\omega_{1})\hat{T})(\hat{T}^{\dagger}\hat{b}(\omega_{2})\hat{T})(\hat{T}^{\dagger}\hat{a}(\omega_{3})\hat{T})|\text{vac}\rangle e^{-i(\omega_{0}-\omega_{3})t_{1}}e^{-i(\omega_{1}-\omega_{2})t_{2}}.\nn
\end{align}
This expression, while complicated at the start can be simplified if we go piece by piece:
\begin{align}
(&\hat{T}^{\dagger}\hat{a}(\omega_{3})\hat{T})=\mathscr{D}_{A'}^{\dagger}(\alpha)\mathscr{D}_{B'}^{\dagger}(\beta)\hat{\mathcal{S}}_{AB}^{\dagger}(r)\hat{H}_{aa'}^{\dagger}\hat{H}_{bb'}^{\dagger}\hat{a}(\omega_{3})\hat{H}_{aa'}\hat{H}_{bb'}\hat{\mathcal{S}}_{AB}(r)\mathscr{D}_{A'}(\alpha)\mathscr{D}_{B'}(\beta),\nn\\
&=\mathscr{D}_{A'}^{\dagger}(\alpha)\mathscr{D}_{B'}^{\dagger}(\beta)\hat{\mathcal{S}}_{AB}^{\dagger}(r)(\hat{H}_{aa'}^{\dagger}\hat{a}(\omega_{3})\hat{H}_{aa'})\hat{\mathcal{S}}_{AB}(r)\mathscr{D}_{A'}(\alpha)\mathscr{D}_{B'}(\beta),\nn\\
&=\mathscr{D}_{A'}^{\dagger}(\alpha)\mathscr{D}_{B'}^{\dagger}(\beta)\hat{\mathcal{S}}_{AB}^{\dagger}(r)(\sqrt{\kappa}e^{-i\phi}\hat{a}(\omega_{3})+\sqrt{1-\kappa\;}\hat{a'}(\omega_{3}))\hat{\mathcal{S}}_{AB}(r)\mathscr{D}_{A'}(\alpha)\mathscr{D}_{B'}(\beta),\nn\\
&=\Big(\sqrt{\kappa}e^{-i\phi}\hat{\mathcal{S}}_{AB}^{\dagger}(r)\hat{a}(\omega_{3})\hat{\mathcal{S}}_{AB}(r)+\sqrt{1-\kappa}\;\mathscr{D}_{A'}^{\dagger}(\alpha)\mathscr{D}_{B'}^{\dagger}(\beta)\hat{a'}(\omega_{3})\mathscr{D}_{A'}(\alpha)\mathscr{D}_{B'}(\beta)\Big),\nn\\
&=\Big(\sqrt{\kappa}e^{-i\phi}\hat{a}(\omega_{3})+\sqrt{\kappa}e^{-i\phi}\sum_{m}\Phi_{m}(\omega_{3})\Big(\hat{A}_{m}(\cosh(r_{m})-1)+\hat{B}^{\dagger}_{m}\sinh(r_{m})\Big)+\sqrt{1-\kappa\;}(\hat{a'}(\omega_{3}) + \alpha f(\omega_{3}))\Big),\nn\\
&=\Big(\sqrt{\kappa}e^{-i\phi}\hat{a}(\omega_{3})+\sqrt{1-\kappa\;}\hat{a'}(\omega_{3}) + \sqrt{1-\kappa\;}\alpha f(\omega_{3})+\sqrt{\kappa}e^{-i\phi}\sum_{m}\Phi_{m}(\omega_{3})\Big(\hat{A}_{m}(\cosh(r_{m})-1)+\hat{B}^{\dagger}_{m}\sinh(r_{m})\Big)\Big).
\end{align}
Similarly, we have for $(\hat{T}^{\dagger}\hat{b}(\omega_{2})\hat{T})$:
\begin{align}
(\hat{T}^{\dagger}\hat{b}(\omega_{2})\hat{T})&=\Big(\sqrt{\kappa}e^{-i\phi}\hat{b}(\omega_{2})+\sqrt{1-\kappa\;}\hat{b'}(\omega_{2}) + \sqrt{1-\kappa\;}\beta g(\omega_{2})\nn\\
&\qquad+\sqrt{\kappa}e^{-i\phi}\sum_{m}\eta_{m}(\omega_{2})\Big(\hat{B}_{m}(\cosh(r_{m})-1)+\hat{A}^{\dagger}_{m}\sinh(r_{m})\Big)\Big).
\end{align}
We condense notation implicitly as follows:
\begin{subequations}
    \begin{align}
        (\hat{T}^{\dagger}\hat{a}(\omega_{3})\hat{T})&=\Big(\sqrt{\kappa}e^{-i\phi}\hat{a}(\omega_{3})\!+\!\sqrt{1-\kappa\;}\hat{a'}(\omega_{3}) \!+\! \sqrt{1-\kappa\;}\alpha f(\omega_{3})\!+\!\sqrt{\kappa}e^{-i\phi}\sum_{m}\!\!\Big(\hat{A}_{m}c_{\Phi m}(\omega_{3})+\hat{B}^{\dagger}_{m}s_{\Phi m}(\omega_{3})\Big)\Big),\\
        (\hat{T}^{\dagger}\hat{b}(\omega_{2})\hat{T})&=\Big(\sqrt{\kappa}e^{-i\phi}\hat{b}(\omega_{2})\!+\!\sqrt{1-\kappa\;}\hat{b'}(\omega_{2}) \!+\! \sqrt{1-\kappa}\;\beta g(\omega_{2})\!+\!\sqrt{\kappa}e^{-i\phi}\sum_{m}\!\!\Big(\hat{B}_{m}c_{\eta m}(\omega_{2})+\hat{A}^{\dagger}_{m}s_{\eta m}(\omega_{2})\Big)\Big).
    \end{align}
\end{subequations}

Next, we apply these sequentially to the vacuum state:
\begin{align}
     &\qquad\quad\;(\hat{T}^{\dagger}\hat{a}(\omega_{3})\hat{T})| vac \rangle=\Big(\sqrt{1-\kappa\;}\alpha f(\omega_{3})+\sqrt{\kappa}e^{-i\phi}\sum_{m}\hat{B}^{\dagger}_{m}s_{\Phi m}(\omega_{3})\Big)|\text{vac}\rangle.\\
  (\hat{T}^{\dagger}&\hat{b}(\omega_{2})\hat{T}) (\hat{T}^{\dagger}\hat{a}(\omega_{3})\hat{T})| vac \rangle\!=\!\!\!\Big(\sqrt{\kappa}e^{-i\phi}\hat{b}(\omega_{2}) \!+\! \sqrt{1-\kappa\;}\beta g(\omega_{2})\!+\!\sqrt{\kappa}e^{-i\phi}\sum_{m}\!\!\Big(\!\hat{B}_{m}c_{\eta m}(\omega_{2})\!+\!\hat{A}^{\dagger}_{m}s_{\eta m}(\omega_{2})\!\Big)\!\Big)\nn\\
  &\qquad\qquad\qquad\qquad\qquad\qquad\times\Big(\sqrt{1-\kappa\;}\alpha f(\omega_{3})+\sqrt{\kappa}e^{-i\phi}\sum_{m}\hat{B}^{\dagger}_{m}s_{\Phi m}(\omega_{3})\Big)|\text{vac}\rangle,\nn\\
  &=\Big((1-\kappa)\beta g(\omega_{2})\alpha f(\omega_{3})+\sqrt{1-\kappa\;}\sqrt{\kappa}e^{-i\phi}\alpha f(\omega_{3})\sum_{m}\hat{A}^{\dagger}_{m}s_{\eta m}(\omega_{2}) +\kappa e^{-2i\phi}\hat{b}(\omega_{2})\sum_{m}\hat{B}^{\dagger}_{m}s_{\Phi m}(\omega_{3})\nn\\
  & \qquad\qquad+ \sqrt{1-\kappa}\sqrt{\kappa}e^{-i\phi}\beta g(\omega_{2})\sum_{m}\hat{B}^{\dagger}_{m}s_{\Phi m}(\omega_{3}) + \kappa e^{-2i\phi}\sum_{m,m'}\hat{B}_{m}\hat{B}_{m'}^{\dagger}c_{\eta m}(\omega_{2})s_{\Phi m'}(\omega_{3}) \nn\\
  &\qquad\qquad\qquad\qquad+\kappa e^{-2i\phi}\sum_{m,m'}\hat{A}_{m}^{\dagger}\hat{B}_{m'}^{\dagger}s_{\eta m}(\omega_{2}
  )s_{\Phi m'}(\omega_{3})\Big)|\text{vac}\rangle,\nn\\
    &=\Big((1-\kappa)\alpha\beta g(\omega_{2})f(\omega_{3})+\kappa e^{-2i\phi}\sum_{m}\eta_{m}(\omega_{2})s_{\Phi m}(\omega_{3})+ \kappa e^{-2i\phi}\sum_{m}c_{\eta m}(\omega_{2})s_{\Phi m}(\omega_{3})\nn\\
  &\qquad\qquad+\sqrt{1-\kappa}\sqrt{\kappa}e^{-i\phi}\alpha f(\omega_{3})\sum_{m}\hat{A}^{\dagger}_{m}s_{\eta m}(\omega_{2}) + \sqrt{1-\kappa}\sqrt{\kappa}e^{-i\phi}\beta g(\omega_{2})\sum_{m}\hat{B}^{\dagger}_{m}s_{\Phi m}(\omega_{3})\nn\\
  &\qquad\qquad\qquad\qquad+\kappa e^{-2i\phi}\sum_{m,m'}\hat{A}_{m}^{\dagger}\hat{B}_{m'}^{\dagger}s_{\eta m}(\omega_{2}
  )s_{\Phi m'}(\omega_{3})\Big)|\text{vac}\rangle,\nn\\
      &=\Big(u_{00}(\omega_{2},\omega_{3})+\sum_{m}u_{m0}(\omega_{2},\omega_{3})\hat{A}_{m}^{\dagger}+\sum_{m'}u_{0,m'}(\omega_{2},\omega_{3})\hat{B}_{m'}^{\dagger} +\sum_{m,m'}u_{mm'}(\omega_{2},\omega_{3})\hat{A}_{m}^{\dagger}\hat{B}_{m'}^{\dagger}\Big)|\text{vac}\rangle.
\end{align}
Note here, that we have made use of the identity: $\hat{b}(\omega_{2})\hat{B}_{m}^{\dagger}|\text{vac}\rangle=\eta_{m}(\omega_{2})|\text{vac}\rangle$.

The expectation value we wish to calculate can then be expressed as the following product:
\begin{align}
\langle vac|(\hat{T}^{\dagger}&\hat{a}^{\dagger}(\omega_{0})\hat{T})(\hat{T}^{\dagger}\hat{b}^{\dagger}(\omega_{1})\hat{T})(\hat{T}^{\dagger}\hat{b}(\omega_{2})\hat{T})(\hat{T}^{\dagger}\hat{a}(\omega_{3})\hat{T})|\text{vac}\rangle=\nn\\
= &\langle vac|\Big(u_{00}^{*}(\omega_{1},\omega_{0})+\sum_{m}u_{m0}^{*}(\omega_{1},\omega_{0})\hat{A}_{m}+\sum_{m'}u_{0,m'}^{*}(\omega_{1},\omega_{0})\hat{B}_{m'} +\sum_{m,m'}u_{mm'}^{*}(\omega_{1},\omega_{0})\hat{A}_{m}\hat{B}_{m'}\Big)\nn\\
&\times \Big(u_{00}(\omega_{2},\omega_{3})+\sum_{n}u_{n0}(\omega_{2},\omega_{3})\hat{A}_{n}^{\dagger}+\sum_{n'}u_{0,n'}(\omega_{2},\omega_{3})\hat{B}_{n'}^{\dagger} +\sum_{n,n'}u_{nn'}(\omega_{2},\omega_{3})\hat{A}_{n}^{\dagger}\hat{B}_{n'}^{\dagger}\Big)|\text{vac}\rangle.
\end{align}
where:
\begin{subequations}
\begin{align}
u_{00}(\omega_{2},\omega_{3})&=\Big((1-\kappa)\alpha\beta g(\omega_{2})f(\omega_{3})+\kappa e^{-2i\phi}\sum_{m}\cosh(r_{m})\sinh(r_{m})\eta_{m}(\omega_{2})\Phi_{m}(\omega_{3})\Big),\\
u_{n0}(\omega_{2},\omega_{3})&=\sqrt{\kappa}\sqrt{1-\kappa}e^{-i\phi}\alpha \sinh(r_{n})f(\omega_{3})\eta_{n}(\omega_{2}),\\
u_{0n}(\omega_{2},\omega_{3})&=\sqrt{\kappa}\sqrt{1-\kappa}e^{-i\phi}\beta \sinh(r_{n})g(\omega_{2})\Phi_{n}(\omega_{3}),\\
u_{nn'}(\omega_{2},\omega_{3})&=\kappa e^{-2i\phi}\sinh(r_{n})\sinh(r_{n'})\eta_{n}(\omega_{2}
  )\Phi_{n'}(\omega_{3}).
\end{align}
\end{subequations}
Because the expectation value we are evaluating is taken with respect to the vacuum state, many cross terms vanish, leading us to:
\begin{align}
\langle vac|&(\hat{T}^{\dagger}\hat{a}^{\dagger}(\omega_{0})\hat{T})(\hat{T}^{\dagger}\hat{b}^{\dagger}(\omega_{1})\hat{T})(\hat{T}^{\dagger}\hat{b}(\omega_{2})\hat{T})(\hat{T}^{\dagger}\hat{a}(\omega_{3})\hat{T})|\text{vac}\rangle=\nn\\
&=\Big(u_{00}^{*}(\omega_{1},\omega_{0})u_{00}(\omega_{2},\omega_{3})+\sum_{m}u_{m0}^{*}(\omega_{1},\omega_{0})u_{m0}(\omega_{2},\omega_{3})+\nn\\
&\qquad+\sum_{m'}u_{0,m'}^{*}(\omega_{1},\omega_{0})u_{0,m'}(\omega_{2},\omega_{3}) +\sum_{m,m'}u_{mm'}^{*}(\omega_{1},\omega_{0})u_{mm'}(\omega_{2},\omega_{3})\Big).
\end{align}

Recalling the definitions of the functions $u_{ij}(\omega_{2},\omega_{3})$, we obtain:
\begin{align}
\langle &vac|(\hat{T}^{\dagger}\hat{a}^{\dagger}(\omega_{0})\hat{T})(\hat{T}^{\dagger}\hat{b}^{\dagger}(\omega_{1})\hat{T})(\hat{T}^{\dagger}\hat{b}(\omega_{2})\hat{T})(\hat{T}^{\dagger}\hat{a}(\omega_{3})\hat{T})|\text{vac}\rangle= \Bigg(|\alpha|^{2}|\beta|^{2}(1-\kappa)^{2}g^{*}(\omega_{1})f^{*}(\omega_{0})g(\omega_{2})f(\omega_{3})+\nn\\
&+\sum_{m}\cosh(r_{m})\sinh(r_{m})\sqrt{\kappa}\sqrt{1-\kappa}\Big(e^{2i\phi}\alpha\beta\eta_{m}^{*}(\omega_{1})\Phi^{*}_{m}(\omega_{0})g(\omega_{2})f(\omega_{3})+e^{-2i\phi}\alpha^{*}\beta^{*}g^{*}(\omega_{1})f^{*}(\omega_{0})\eta_{m}(\omega_{2})\Phi_{m}(\omega_{3})\Big)+\nn\\
&+ \sum_{m,m'}\cosh(r_{m})\sinh(r_{m})\cosh(r_{m'})\sinh(r_{m'})\kappa^{2}\eta_{m}^{*}(\omega_{1})\Phi^{*}_{m}(\omega_{0})\eta_{m'}(\omega_{2})\Phi_{m'}(\omega_{3})+\nn\\
&+ \sum_{m} \sinh^{2}(r_{m})\kappa(1-\kappa)\Big(|\alpha|^{2}f^{*}(\omega_{0})\eta_{m}^{*}(\omega_{1})f(\omega_{3})\eta_{m}(\omega_{2}) + |\beta|^{2}g^{*}(\omega_{1})\Phi_{m}^{*}(\omega_{0}) g(\omega_{2})\Phi_{m}(\omega_{3})\Big)+\nn\\
&+ \sum_{m,m'}\Big(\sinh(r_{m})\sinh(r_{m'})\kappa^{2}\eta_{m}^{*}(\omega_{1}
  )\Phi_{m'}^{*}(\omega_{0})\sinh(r_{m})\sinh(r_{m'})\eta_{m}(\omega_{2})\Phi_{m'}(\omega_{3})\Big)\Bigg).
\end{align}

From this, we can find the joint coincidence count rate:
\begin{align}
R_{c}(t_{1},&t_{2})=\int\frac{d\omega_{0}d\omega_{1}d\omega_{2}d\omega_{3}}{(2\pi)^{2}}\langle\text{vac}|(\hat{T}^{\dagger}\hat{a}^{\dagger}(\omega_{0})\hat{T})(\hat{T}^{\dagger}\hat{b}^{\dagger}(\omega_{1})\hat{T})(\hat{T}^{\dagger}\hat{b}(\omega_{2})\hat{T})(\hat{T}^{\dagger}\hat{a}(\omega_{3})\hat{T})|\text{vac}\rangle e^{-i(\omega_{0}-\omega_{3})t_{1}}e^{-i(\omega_{1}-\omega_{2})t_{2}},\nn\\
&=\bigg(|\alpha|^{2}|\beta|^{2}(1-\kappa)^{2}|\tilde{f}(t_{1})|^{2}|\tilde{g}(t_{2})|^{2} +2\kappa(1-\kappa)\sum_{m}\cosh(r_{m})\sinh(r_{m})\text{Re}\Big[\alpha\beta e^{2i\phi}\tilde{\Phi}_{m}^{*}(t_{1})\tilde{f}(t_{1})\tilde{\eta}_{m}^{*}(t_{2})\tilde{g}(t_{2})\Big]+\nn\\
&+\kappa^{2}\Big|\sum_{m}\cosh(r_{m})\sinh(r_{m})\tilde{\Phi}^{*}_{m}(t_{1})\tilde{\eta}_{m}^{*}(t_{2})\Big|^{2}+\nn\\
&+\kappa(1-\kappa)\sum_{m}\sinh^{2}(r_{m})\Big(|\alpha|^{2}|\tilde{f}(t_{1})|^{2}|\tilde{\eta}_{m}(t_{2})|^{2} + |\beta|^{2}|\tilde{\Phi}_{m}(t_{1})|^{2}|\tilde{g}(t_{2})|^{2}\Big)+\nn\\
&+\kappa^{2}\Big(\sum_{m}\sinh^{2}(r_{m})|\tilde{\Phi}_{m}(t_{1})|^{2}\Big)\Big(\sum_{m'}\sinh^{2}(r_{m'})|\tilde{\eta}_{m'}(t_{2})|^{2}\bigg),
\end{align}
which further simplifies to:
\begin{align}
R_{c}(t_{1},t_{2})&=\bigg(\Big(|\alpha|^{2}(1-\kappa)|\tilde{f}(t_{1})|^{2} + \kappa\sum_{m}\sinh^{2}(r_{m})|\tilde{\Phi}_{m}(t_{1})|^{2}\Big)\Big(|\beta|^{2}(1-\kappa)|\tilde{g}(t_{2})|^{2} + \kappa\sum_{m}\sinh^{2}(r_{m})|\tilde{\eta}_{m}(t_{2})|^{2}\Big)+\nn\\
&+2\kappa(1-\kappa)\sum_{m}\cosh(r_{m})\sinh(r_{m})\text{Re}\Big[\alpha\beta e^{2i\phi}\tilde{\Phi}_{m}^{*}(t_{1})\tilde{f}(t_{1})\tilde{\eta}_{m}^{*}(t_{2})\tilde{g}(t_{2})\Big] +\nn\\
&+\Big|\kappa\sum_{m}\cosh(r_{m})\sinh(r_{m})\tilde{\Phi}^{*}_{m}(t_{1})\tilde{\eta}_{m}^{*}(t_{2})\Big|^{2}\bigg).
\end{align}
With the coincidence count rate simplified, we can now take the low-squeezing approximation, $(r_{m}\ll1)$, to obtain a simpler formula for the coincidence count rate when we are in the low-power regime that allows us to do coincidence counting experimentally. In this limit, we have $((\cosh(r_{m}),\sinh(r_{m}))\rightarrow (1,r_{m}))$, giving us:
\begin{align}
R_{c}(t_{1},t_{2})&\rightarrow\bigg(\Big(|\alpha|^{2}(1-\kappa)|\tilde{f}(t_{1})|^{2} + r^{2}\kappa\sum_{m}\lambda_{m}|\tilde{\Phi}_{m}(t_{1})|^{2}\Big)\Big(|\beta|^{2}(1-\kappa)|\tilde{g}(t_{2})|^{2} + r^{2}\kappa\sum_{m}\lambda_{m}|\tilde{\eta}_{m}(t_{2})|^{2}\Big)+\nn\\
&+2r\kappa(1-\kappa)\text{Re}\Big[\sum_{m}\alpha\beta e^{2i\phi}\sqrt{\lambda_{m}}\tilde{\Phi}_{m}^{*}(t_{1})\tilde{\eta}_{m}^{*}(t_{2})\tilde{f}(t_{1})\tilde{g}(t_{2})\Big] +\Big|r\kappa\sum_{m}\sqrt{\lambda_{m}}\tilde{\Phi}^{*}_{m}(t_{1})\tilde{\eta}_{m}^{*}(t_{2})\Big|^{2}\bigg).
\end{align}

The single-photon probability density $\rho_{1}(t_{1})$ is obtained from the normalized joint intensity though integration:
\begin{equation}
\rho_{1}(t_{1})\equiv\int dt_{2}|\tilde{\psi}(t_{1},t_{2})|^{2}=\sum_{m}\lambda_{m}|\tilde{\Phi}_{m}(t_{1})|^{2}.
\end{equation}
The other marginal density $\rho_{2}(t_{2})$ is defined, similarly. With this, the coincidence count rate can be further simplified:
\begin{align}
R_{c}(t_{1},t_{2})&\rightarrow\bigg(\Big(|\alpha|^{2}(1-\kappa)|\tilde{f}(t_{1})|^{2} + r^{2}\kappa\rho_{1}(t_{1})\Big)\Big(|\beta|^{2}(1-\kappa)|\tilde{g}(t_{2})|^{2} + r^{2}\kappa\rho_{2}(t_{2})\Big)+\nn\\
&+2r\kappa(1-\kappa)\text{Re}\Big[\alpha\beta e^{2i\phi}\tilde{\psi}^{*}(t_{1},t_{2})\tilde{f}(t_{1})\tilde{g}(t_{2})\Big] +\Big|r\kappa\tilde{\psi}^{*}(t_{1},t_{2})\Big|^{2}\bigg)
\end{align}

Retaining only terms up to linear order in $r$, we obtain:
\begin{align}
R_{c}(t_{1},t_{2})&\approx\bigg(|\alpha|^{2}|\beta|^{2}(1-\kappa)^{2}|\tilde{f}(t_{1})|^{2}|\tilde{g}(t_{2})|^{2} +2r\kappa(1-\kappa)\text{Re}\Big[\alpha\beta e^{2i\phi}\tilde{\psi}^{*}(t_{1},t_{2})\tilde{f}(t_{1})\tilde{g}(t_{2})\Big]\bigg),
\end{align}
which also retains the portion of the coincidence count rate signal that bears the information about $\tilde{\psi}(t_{1},t_{2})$  that can be obtained through a series of overlaps with different frequency filters. That said, we can obtain an even simpler expression if we keep one of the higher order terms in $r$:
\begin{align}\label{Rct1t2}
R_{c}(t_{1},t_{2})&\approx\bigg|\alpha\beta e^{2i\phi}(1-\kappa)\tilde{f}(t_{1})\tilde{g}(t_{2}) +r\kappa\tilde{\psi}(t_{1},t_{2})\bigg|^{2}.
\end{align}

\subsection{Simplification of Dual-heterodyne interaction from four modes to two}\label{DualHDSimp}
The state of the electromagnetic field, prior to detection, is given by the following unitary evolution operator $\hat{T}$ acting on the vacuum state of modes $\hat{a},\hat{a}',\hat{b}$ and $\hat{b}'$.
\begin{equation}
|\Psi\rangle=\hat{H}_{aa'}\hat{H}_{bb'}\hat{\mathcal{S}}_{AB}(r)\mathscr{D}_{A'}(\alpha)\mathscr{D}_{B'}(\beta)|\text{vac}\rangle = \hat{T}|\text{vac}\rangle,
\end{equation}
In this subsection, we shall show how the overall action on modes $\hat{a}$ and $\hat{b}$ may be described as a pair of coherent displacements following the biphoton creation.

Using multiple instances of $\hat{H}_{aa'}^{\dagger}\hat{H}_{aa'}=\hat{H}_{bb'}^{\dagger}\hat{H}_{bb'}=\hat{I}$, and the fact that $\hat{\mathcal{S}}_{AB}(r)$ commutes with $\mathscr{D}_{A'}(\alpha)\mathscr{D}_{B'}(\beta)$ we can express this state in terms of hadamard-shifted operators:
\begin{align}
|\Psi\rangle &=\hat{H}_{aa'}\hat{H}_{bb'}\mathscr{D}_{A'}(\alpha)\mathscr{D}_{B'}(\beta)(\hat{H}_{aa'}^{\dagger}\hat{H}_{bb'}^{\dagger}\hat{H}_{aa'}\hat{H}_{bb'})\hat{\mathcal{S}}_{AB}(r)(\hat{H}_{aa'}^{\dagger}\hat{H}_{bb'}^{\dagger}\hat{H}_{aa'}\hat{H}_{bb'})|\text{vac}\rangle\nn\\
&=(\hat{H}_{aa'}\hat{H}_{bb'}\mathscr{D}_{A'}(\alpha)\mathscr{D}_{B'}(\beta)\hat{H}_{aa'}^{\dagger}\hat{H}_{bb'}^{\dagger})(\hat{H}_{aa'}\hat{H}_{bb'}\hat{\mathcal{S}}_{AB}(r)\hat{H}_{aa'}^{\dagger}\hat{H}_{bb'}^{\dagger})\hat{H}_{aa'}\hat{H}_{bb'}|\text{vac}\rangle\nn\\
&=(\hat{H}_{aa'}\hat{H}_{bb'}\mathscr{D}_{A'}(\alpha)\mathscr{D}_{B'}(\beta)\hat{H}_{aa'}^{\dagger}\hat{H}_{bb'}^{\dagger})(\hat{H}_{aa'}\hat{H}_{bb'}\hat{\mathcal{S}}_{AB}(r)\hat{H}_{aa'}^{\dagger}\hat{H}_{bb'}^{\dagger})|\text{vac}\rangle\nn\\
&=(\hat{H}_{aa'}\mathscr{D}_{A'}(\alpha)\hat{H}_{aa'}^{\dagger})(\hat{H}_{bb'}\mathscr{D}_{B'}(\beta)\hat{H}_{bb'}^{\dagger})(\hat{H}_{aa'}\hat{H}_{bb'}\hat{\mathcal{S}}_{AB}(r)\hat{H}_{aa'}^{\dagger}\hat{H}_{bb'}^{\dagger})|\text{vac}\rangle
\end{align}

\begin{subequations}
\begin{align}
\hat{H}_{aa'}\hat{a}(\omega)\hat{H}_{aa'}^{\dagger}&=\sqrt{\kappa}\;e^{i\phi}\hat{a}(\omega) + \sqrt{1-\kappa}\;\hat{a}'(\omega),\\
\hat{H}_{aa'}\hat{a}'(\omega)\hat{H}_{aa'}^{\dagger}&=\sqrt{1-\kappa}\;\hat{a}(\omega) - \sqrt{\kappa}\;e^{-i\phi} \hat{a}'(\omega).
\end{align}
\end{subequations}

\begin{align}
|\Psi\rangle&=(\mathscr{D}_{A}(\alpha\sqrt{1-\kappa})\mathscr{D}_{A'}(-\alpha e^{-i\phi}\sqrt{\kappa}))(\mathscr{D}_{B}(\beta\sqrt{1-\kappa})\mathscr{D}_{B'}(-\beta e^{-i\phi}\sqrt{\kappa}))(\hat{H}_{aa'}\hat{H}_{bb'}\hat{\mathcal{S}}_{AB}(r)\hat{H}_{aa'}^{\dagger}\hat{H}_{bb'}^{\dagger})|\text{vac}\rangle
\end{align}

\begin{align}
(\hat{H}_{aa'}\hat{H}_{bb'}\hat{\mathcal{S}}_{AB}(r)\hat{H}_{aa'}^{\dagger}\hat{H}_{bb'}^{\dagger})&=\prod_{k}(\hat{H}_{aa'}\hat{H}_{bb'}\hat{\mathcal{S}}_{A_{k}B_{k}}(r_{k})\hat{H}_{aa'}^{\dagger}\hat{H}_{bb'}^{\dagger})=\prod_{k}(\hat{H}_{aa'}\hat{H}_{bb'}e^{r_{k}\hat{A}_{k}^{\dagger}\hat{B}_{k}^{\dagger}}\hat{H}_{aa'}^{\dagger}\hat{H}_{bb'}^{\dagger})\nn\\
&=\prod_{k}e^{r_{k}(\hat{H}_{aa'}\hat{A}_{k}^{\dagger}\hat{H}_{aa'}^{\dagger})(\hat{H}_{bb'}\hat{B}_{k}^{\dagger}\hat{H}_{bb'}^{\dagger})}=\prod_{k}e^{r_{k}(\sqrt{\kappa}e^{-i\phi}\hat{A}_{k}^{\dagger} +\sqrt{1-\kappa}\hat{A}_{k}^{'\dagger})(\sqrt{\kappa}e^{-i\phi}\hat{B}_{k}^{\dagger} + \sqrt{1-\kappa}\hat{B}_{k}^{'\dagger})}\nn\\
&=\prod_{k}e^{r_{k}(\kappa e^{-2i\phi}\hat{A}_{k}^{\dagger}\hat{B}_{k}^{\dagger} +\sqrt{\kappa(1-\kappa)}e^{-i\phi}(\hat{A}_{k}^{\dagger}\hat{B}_{k}^{'\dagger} +\hat{A}_{k}^{'\dagger}\hat{B}_{k}^{\dagger}) + (1-\kappa)\hat{A}_{k}^{'\dagger}\hat{B}_{k}^{'\dagger})}
\end{align}
In the low squeezing regime, and assuming $\kappa$ is near unity (as would be the case for the $99/1$ beamsplitter used in the setup), this simplifies to:
\begin{align}
(\hat{H}_{aa'}\hat{H}_{bb'}\hat{\mathcal{S}}_{AB}(r)\hat{H}_{aa'}^{\dagger}\hat{H}_{bb'}^{\dagger})&\approx\prod_{k}\hat{\mathcal{S}}_{A_{k}B_{k}}(r_{k}\sqrt{\kappa}e^{-i\phi})
\end{align}
which, when tracing over modes $\hat{a}'$ and $\hat{b}'$, gives us the state:
\begin{align}
|\Psi\rangle&\approx\mathscr{D}_{A}(\alpha\sqrt{1-\kappa})\mathscr{D}_{B}(\beta\sqrt{1-\kappa})\hat{\mathcal{S}}_{AB}(r\sqrt{\kappa} e^{-i\phi})|\text{vac}\rangle
\end{align}
as depicted (up to a phase factor) in Fig.~\ref{DualHeterodyneDiagramShort}.

\newpage

\section{How treating amplitudes like probability densities can conservatively estimate entropies}\label{AppMajorization}
Back in the body of this work, we utilized a fact of information theory that all probability distributions are majorized by (i.e., are more mixed than) what one would obtain from squaring the elements of the given distribution and renormalizing the result. This was the critical fact that allowed us to say that the ersatz probability distribution obtained by taking $\psi(\omega_{+},\omega_{-})$ and renormalizing, must be majorized by the underlying probability distribution described by $|\psi(\omega_{+},\omega_{-})|^{2}$. In this Appendix, we provide a simplified proof of this for discrete probability distributions.

Let $\vec{p}$ be a vector in $\mathbb{R}^{n}$ whose components are non-negative, and where the sum of all components added together is unity (i.e., corresponding to some probability distribution). Let the components of $\vec{p}$, denoted $\{p_{i}\}_{i=1}^{n}$, be sorted in descending order so that $p_{i}\geq p_{i+1}$.

Let us partition the set $i\in\{1,2,...,n\}$ into the disjoint sets $\{1,2,...,k\}$ and $\{k+1,k+2,...,n\}$. Owing to our descending order, we have:
\begin{align}
p_{i}&\geq p_{j}\;\;\;\forall(i,j)\in(\{1,k\},\{k+1,n\}).
\end{align}
This inequality remains true, even if we multiply both sides of the inequality by the same non-negative factor $p_{i}p_{j}$:
\begin{align}
p_{i}^{2}p_{j}&\geq p_{i}p_{j}^{2}\;\;\;\forall(i,j)\in(\{1,k\},\{k+1,n\}).
\end{align}
Since this is true for each combination of $(i,j)$, it must also be true when summing over all combinations of $(i,j)$:
\begin{equation}
\sum_{i=1}^{k}\sum_{j=k+1}^{n} p_{i}^{2}p_{j}\geq \sum_{i=1}^{k}\sum_{j=k+1}^{n} p_{i}p_{j}^{2}.
\end{equation}
Rearranging indices, this becomes:
\begin{equation}\label{eqSum}
\sum_{i=1}^{k}\sum_{j=k+1}^{n} p_{i}^{2}p_{j}\geq \sum_{i=k+1}^{n}\sum_{j=1}^{k} p_{i}^{2}p_{j}.
\end{equation}
Since the components $p_{i}$ must add to unity, we may use the identity:
\begin{equation}
    \sum_{j=k+1}^{n}p_{j}=1 - \sum_{j=1}^{k}p_{j},
\end{equation}
to simplify the inequality \eqref{eqSum} further:
\begin{align}
\sum_{i=1}^{k} p_{i}^{2}-\sum_{i=1}^{k}\sum_{j=1}^{k} p_{i}^{2}p_{j}&\geq \sum_{i=k+1}^{n}\sum_{j=1}^{k} p_{i}^{2}p_{j}\\
\sum_{i=1}^{k} p_{i}^{2}&\geq \sum_{i=1}^{n}\sum_{j=1}^{k} p_{i}^{2}p_{j}=\Big(\sum_{i=1}^{n}p_{i}^{2}\Big)\sum_{j=1}^{k}p_{j}.
\end{align}
As a result, we find:
\begin{equation}\label{NearMajIneq}
\sum_{j=1}^{k}q_{j}\equiv \frac{\sum_{i=1}^{k} p_{i}^{2}}{\Big(\sum_{i=1}^{n}p_{i}^{2}\Big)}\geq\sum_{j=1}^{k}p_{j},
\end{equation}
where $\vec{q}$ is its own probability distribution defined by squaring the elements of $\vec{p}$ and renormalizing. Since the sum of the $k$ largest elements of $\vec{q}$ is greater than or equal to the sum of the $k$ largest elements of $\vec{p}$, this proves our majorization relationship.

\newpage

\section{Separability of time statistics}\label{app:sep}

\begin{figure}[ht]
\includegraphics[width=0.5\linewidth]{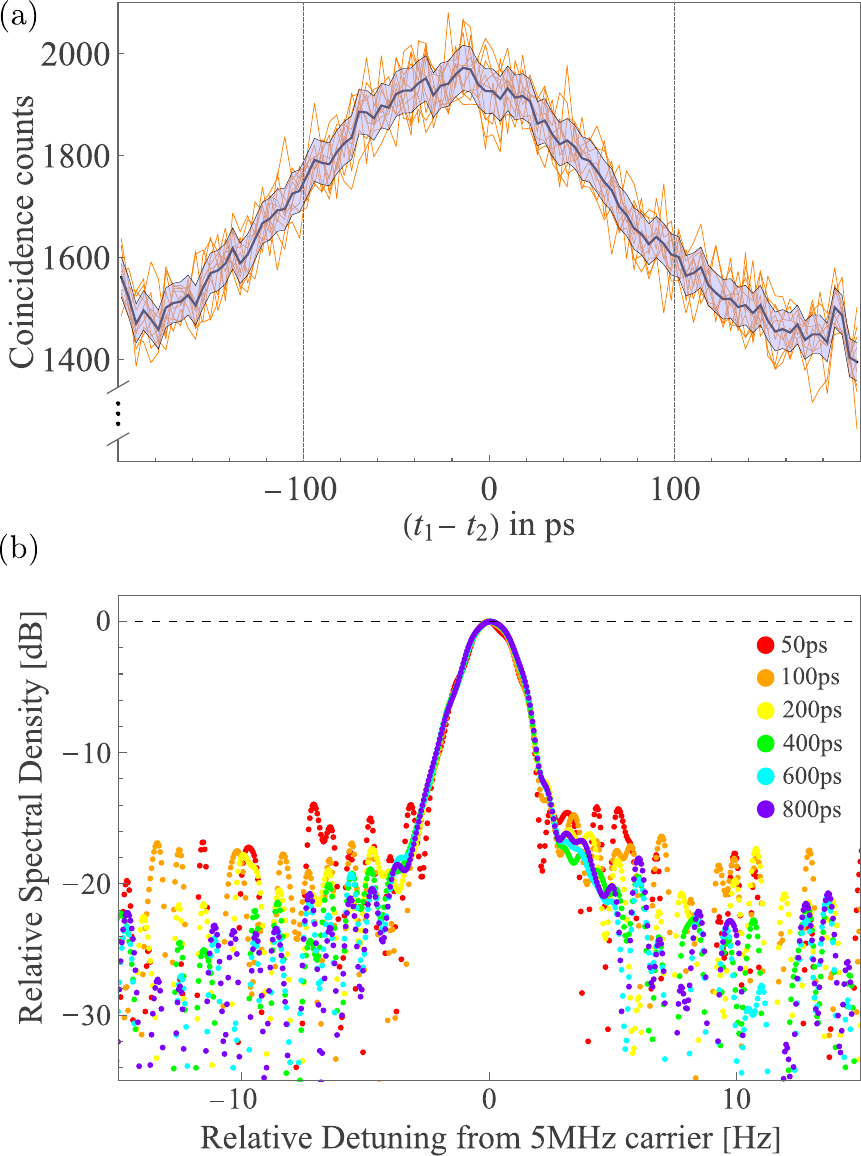}
\caption{Experimental evidence for separability relies on showing statistical invariance between the sum and difference degrees of freedom. (a) In the $t_-$ direction, we aggregate 10 coincidence count histograms of 30-second duration (thin orange lines) (with local oscillators turned on), representing variation over $t_+$. Overlaid in black, is the mean histogram obtained from these data sets. The blue shading above and below this line represents one standard deviation assuming Poisson counting statistics. The large background is due to contributions from the local oscillators. This data is consistent with the underlying $t_-$ distribution being stationary over $t_+$ ($p=0.2159$ and $V=0.0078$ for the likelihood ratio test). (b) Figure showing empirical frequency spectrum of $\omega_+$ as a function of different coincidence count window sizes over $t_-$. We see that the primary shape of the spectrum is unchanged, albeit with a larger noise floor, which is a consequence of the reduced number of total coincidence counts when decreasing our measurement window in $t_{-}$. Taken together, we see that the biphotons' statistics in $(t_{+},\omega_{+})$ are approximately independent of the statistics in $(t_{-},\omega_{-})$.
}\label{TimeStabilitySample}
\end{figure}

\newpage

\section{How to Incoherently Combine Measurements} \label{AppIncoherentCombination}
Although we want to directly estimate the underlying frequency spectrum $\tilde{p}(\omega)$, the phase drift in our fibers results in needing to break up our dataset into to finite time intervals. Specifically, we consider block intervals of duration $\Delta t$, 
\begin{align}
[t_0, t_0+\Delta t),\quad[t_0+\Delta t, t_0+2\Delta t),\quad[t_0+k\Delta t, t_0+(k+1)\Delta t)
\end{align}
where $t_0$ is introduced as an absolute reference.

Since time tags are sampled from some underlying probability density $p_k(t)$, its Fourier transform, $\tilde{p}_k(\omega)$, is estimated by the sample average phasor in the limit of large $n_k$. We see this by identifying a particular time block, $k$, composed of $n_k$ time tags, $t_j$, and the sample average phasor:
\begin{align}
A_k(\omega) = \frac{1}{n_k}\sum_{j\in k}e^{-i\omega t_j}
\xrightarrow[n_k\to\infty]{}
\mathbb{E}\!\left[e^{-i\omega t}\right]
=\int e^{-i\omega t}p_k(t) dt = \tilde{p}_k(\omega).
\label{eq:expect_to_fft}
\end{align}

Assuming that the phase drift is slow such that there is an underlying beat frequency amplitude, $\vert A(\omega) \vert$, which is common between these block amplitudes, $\vert A_k(\omega) \vert$, our goal is to combine the block intensities $\vert A_k(\omega)|^2$ in a way that converges to $\vert A(\omega)|^2$ in the limit of large data sets. We may do this for values of $\Delta t$ long enough to contain many oscillations of the beat frequency, but still small enough that phase drift artifacts are negligible in comparison to the observed signal. Observing that for a particular time block, $k$,
\begin{align}
\vert A_k \vert^2 &= \frac{1}{n_k^2}\sum_{j,l}
e^{-i\omega (t_j - t_l)} 
= \frac{1}{n_k^2}\left(n_k + \sum_{j\ne l}e^{-i\omega (t_j - t_l)}\right),
\end{align}
we see that the $j=l$ self-pair contributions will add constructively regardless of the interrogated frequency, $\omega$. Na\"ively averaging $\vert A_k\vert^2$ will therefore introduce a constant offset. To address this, we define the \emph{unbiased} spectral content $S_{k}$ given by:
\begin{align}
S_k \equiv \sum_{\{j\ne l\}\in k}e^{-i\omega (t_j - t_l)} &= n_k^2\vert A_k \vert^2 - n_k,
\end{align}
which contains contributions from $n_k(n_k-1)$ distinct ordered time-tag pairs. Summing $S_k$ over all blocks and normalizing by the total number of such pairs provides the following unbiased estimate for $\vert A(\omega)\vert^2$,
\begin{align}
    \vert A(\omega)\vert^2 = \frac{\sum_k S_k}{\sum_k n_k(n_k-1)} = \frac{\sum_k (n_k^2\vert A_k(\omega) \vert^2 - n_k)}{\sum_k n_k(n_k-1)}.
\end{align}
In the limit of large $n_k$, Eq.~\eqref{eq:expect_to_fft} gives $A_k(\omega)\rightarrow\tilde{p}_k(\omega)$. Substituting this into the above equation gives
\begin{align}
    \vert A(\omega)\vert^2 \xrightarrow[n_k\to\infty]{} 
    \frac{\sum_kn_k(n_k-1)\vert \tilde{p}_k(\omega) \vert^2
    }{
    \sum_k n_k(n_k-1)
    }.
\end{align}
Thus, when the spectral magnitude is common between blocks, $\vert\tilde{p}_k (\omega)\vert = \vert\tilde{p} (\omega)\vert$, the estimate converges to
\begin{align}
    \vert A(\omega)\vert^2 \rightarrow \vert\tilde{p}(\omega)\vert ^2.
\end{align}

\newpage

\section{Extended Experimental Diagram}\label{ExpDiagramFull}

\begin{figure*}[ht]
\includegraphics[width=\linewidth]{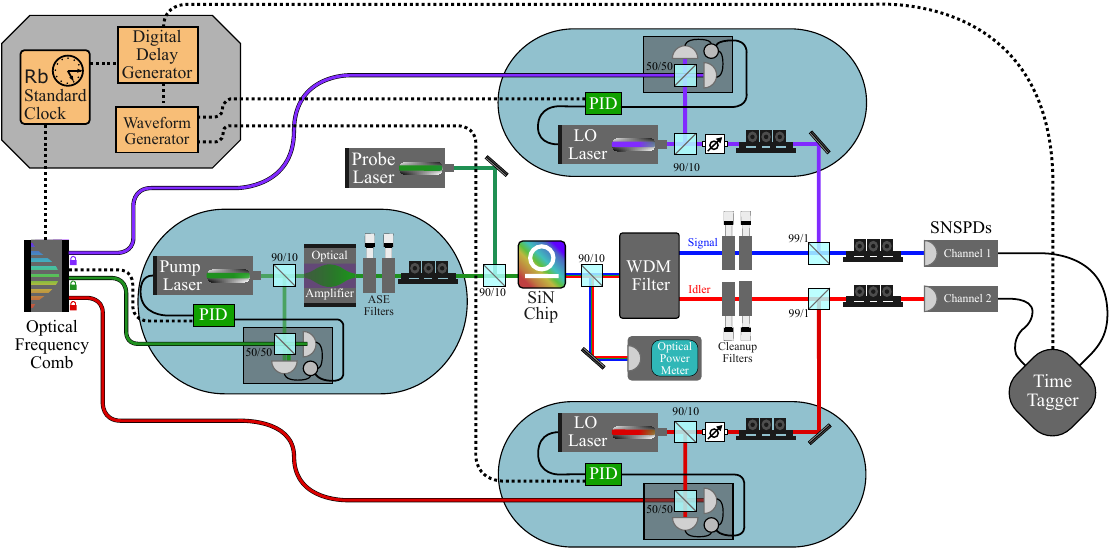}
\caption{Full diagram of apparatus for dual-heterodyne measurement of biphotons. The rounded areas highlighted in blue show the primary pump and local oscillator light sources, where optical interference between optical frequency comb lines and the lasers are used to generate an RF beat signal, which, with the clock signal from the Rubidium standard clock, feeds into the control electronics (PID) used to stabilize the respective lasers. The octagonal gray region in the upper left shows the primary elements used in creating the clock signals used to synchronize different elements of the setup. The dotted curves represent the clock signal and how it is routed to these setup elements.}
\end{figure*}

\newpage

\section{Calibration and initialization of experiment}\label{CalibrationApp}
With the experimental setup given, we first tune the pump to be centered with respect to a resonance of the microring resonator (MRR) photon pair source, and then lock it to the frequency comb. Once the pump is set/locked, we obtain an improved profile of the MRR transmission spectrum by combining the pump and a lower-power Keysight laser using a 90/10 splitter, and sweeping the Keysight laser frequency. This compensates for any thermo-optic or intensity-dependent-refraction effects that would shift these resonances due to the relatively high pump power required for SFWM.

With the rough tuning complete, we obtain a more precise value for the resonance associated to the signal light by stimulated four-wave mixing. Then, we lock the pump laser, the signal local oscillator (LO), and the idler LO to the Menlo Frequency comb, and start taking data. As a consequence of locking to the frequency comb, we know the detunings of each laser from its nearest comb line.

\subsection{Initialization and synchronization}
The pump and local oscillator (LO) lasers are each locked to a common frequency comb (Menlo). Using a $10$ MHz rubidium standard (Stanford Research FS725), the frequency comb is stabilized to carrier envelope offset frequency $\omega_{CEO}/(2\pi)=35$ MHz, and repetition rate $\Delta\omega/(2\pi)=250$ MHz. Stabilization ensures that every comb line is determined by these two frequencies along with the line's integer value, $n$:
\begin{align}
    \omega = \omega_{CEO} + n \Delta\omega.
\end{align}

Locking of the lasers begins by splitting and mixing the comb with each laser on dedicated photodetectors. Using the same clock standard, radio frequency tones $\sim\!40$ MHz are supplied alongside the heterodyne signals of the photodetectors to phase lock loop (PLL) boxes ($2\times$Toptica FALC for LOs and Menlo Synchro for pump). The PLL boxes provide error signals which feed back on each diode laser's current, closing the loop for PID control. The lasers are also tapped (90:10) and routed to a calibrated wavemeter (HighFinesse). The wavemeter is sufficiently accurate ($\sim$MHz) for inferring which comb line is being locked-to as well as which-side of the line.

Components such as the timetagger (TimeTagger X) and tone generators (Keysight-33600A), require a 10 MHz TTL signal for clock synchronizing. This is not compatible with the sinusoid output of the rubidium standard. A digital delay generator compatible with the sinusoidal output (Stanford Research model DG645) was unable to directly generate $10$ MHz pulses. Instead, two channels were internally delayed and programmed to produce $5$ MHz top-hat pulses. The outputs were combined on a RF splitter, resulting in $10$ MHz pulses. All TTL clock inputs were supplied by this signal, ensuring frequency agreement between all electrical components. Without this additional step, RF frequencies on the order of $100$ MHz would exhibit disagreement on the order of $10$ Hz, due to the free running clocks.

\subsection{Comb locking}
Considering a frequency comb of repetition rate $\Delta\omega/(2\pi)$ and carrier envelope offset $\omega_{CEO}/(2\pi)$, our experiment involves locking both the pump and local oscillator (LO) lasers to it in a calculated way. In particular, we choose their comb-locked frequencies to be
\begin{subequations}
\begin{align}
\omega_{p}&=\omega_{CEO}+n_{p}\Delta\omega +\delta_{p},\\
\omega_{f}&=\omega_{CEO}+n_{f}\Delta\omega +\delta_{f},\\
\omega_{g}&=\omega_{CEO}+n_{g}\Delta\omega +\delta_{g},
\end{align}
\end{subequations}
with $(n_{p},n_{f},n_{g})$ representing integer numbers of comb lines and $(\delta_{p},\delta_{f},\delta_{g})/(2\pi)$ representing the RF phase locking frequencies relative to each laser. Photons generated through spontaneous four wave mixing (SFWM) obey energy conservation with the pump photons that generate them such that $2\omega_p = \omega_s + \omega_i$. Mentioned in Eq.~\eqref{OmegaPlusMinusDefs}, detected RF frequencies, $\Omega_\pm$ are parametrized through the relations:
\begin{subequations}
\begin{align}
\omega_{g}+\omega_{f} &= 2\omega_{p} + \Omega_{+}, \\
\omega_{g}-\omega_{f} &= 2\omega_{\text{FSR}} + \Omega_{-}.
\end{align}
\end{subequations}
Substituting in the comb-locked laser frequencies gives
\begin{align}
\Omega_{+}
=&
(n_{g}+n_{f}-2n_{p})\Delta\omega 
+(\delta_{g}+\delta_{f}-2\delta_{p} ),
\end{align}
such that by choosing $2n_p = n_s + n_i$, the value of $\Omega_{+}$ is entirely determined by the RF sum $(\delta_{g}+\delta_{f}-2\delta_{p})$. In the body of the paper, we chose
\begin{align}
\delta_{p}=\delta_{f}=2\pi\times40\text{ MHz}, \quad \delta_{g}=2\pi\times45\text{ MHz}
\end{align}
resulting in the measured biphoton beat centered at frequency $\Omega_+=2\pi\times5$ MHz. We note that the amplitude of the beat is reliant on the LOs being within proximity of the spectrum of the biphotons. In theory, this is determined by $\Omega_-$, which tells you how far the LOs are away from the center of the biphoton spectrum. 

For the MRR source, the FSR determines the signal and idler center frequencies relative to the pump. We identified the optimal LO configuration by pumping the resonator and  seeding it with a second laser to generate stimulated four wave mixing. The seed laser is swept roughly $50$ GHz around a signal/idler resonance, and the frequency which maximizes the detected signal in the sister photon's filter bank is identified. The LO is locked to the nearest comb line and a wavemeter is used to count the number of tines away it is from the pump. The other local oscillator is locked an equal number of tines away on the opposite side of the pump, ensuring energy conservation up to the RF detuning. In Appendix~\ref{detectorbandwidthAppendix}, we show how this technique can be used to find the effective bandwidth of the SNSPDs, which is determined by their timestamped jitter, in agreement with existing theory.

Furthermore, details on how to explicitly set $\Omega_-$ were not discussed because it is not an observable we need for bounding the Entanglement of Formation. In practice $\Omega_{-}$ is usually much higher than the bandwidth of our detection equipment, whose sensitivity tapers off at the GHz-scale, as shown in Appendix \ref{detectorbandwidthAppendix}. Moreover, the $t_-$ distribution is generally too narrow for a beat in $\Omega_-$ to be resolved, but its influence is exhibited as subtle phase ramp in $t_-$ as illustrated in Appendix~\ref{AppPhaseDrift}. Such a phase ramp when coherently summed over, as we do when binning in the $t_-$ degree of freedom, could result in a reduced integrated amplitude due to phase interference effects. Our data shows that we are well beyond this regime even in situations where the bin width is the full $t_-$ histogram.

\newpage

\section{Normal-Laplace distribution: Parameters and statistics}\label{AppNormalLaplace}
The normal-Laplace distribution $\rho_{NL}(x)$ is the distribution arising from the sum of two independent random variables, one having a Gaussian distribution of mean $\mu$ and standard deviation $\sigma$, and the other having a Laplace distribution centered at zero with decay constant $\lambda$. This models our coincidence count histogram well, as the arrival time of any one photon may be modeled as a combination of Poisson processes with Gaussian noise. 

Where the component Laplace $\rho_{L}(x)$ and Gaussian $\rho_{N}(x)$ distributions are given by:
\begin{equation}
\rho_{L}(x) = \frac{\lambda}{2} e^{-\lambda |x - \mu|}\qquad\quad: \qquad\qquad \rho_{N}(x) = \frac{1}{ \sqrt{2\pi\sigma^{2}}} e^{-\frac{(x - \mu)^{2}}{2\sigma^{2}}},
\end{equation}
the normal-Laplace distribution is given by the formula:
\begin{equation}
\rho_{NL}(x) = \frac{\lambda}{4} e^{\frac{\lambda^2 \sigma^2}{2}} \left[ e^{-\lambda(x - \mu)} \operatorname{erfc}\left( \frac{\lambda \sigma}{\sqrt{2}} - \frac{x - \mu}{\sqrt{2} \sigma} \right) + e^{\lambda(x - \mu)} \operatorname{erfc}\left( \frac{\lambda \sigma}{\sqrt{2}} + \frac{x - \mu}{\sqrt{2} \sigma} \right) \right]
\end{equation}
where $\operatorname{erfc}(x)$ is the complementary error function:
\begin{equation}
\operatorname{erfc}(x) = \frac{2}{\sqrt{\pi}} \int_{x}^{\infty} e^{-t^2} dt.
\end{equation}
In terms of the parameters of the component distributions, the normal-Laplace distribution has mean $\langle x\rangle=\mu$ and variance $\langle x^{2}\rangle-\langle x\rangle^{2}=\sigma^{2} + \frac{2}{\lambda^{2}}$.

There is no simple closed formula for the entropy of the normal-Laplace distribution $\rho_{NL}(x)$, but we can place relatively close upper and lower bounds to this entropy to specify it to within a narrow range. The upper limit is the maximum entropy over all probability distributions for a given variance (the variance here being $\sigma^{2}+2/\lambda^{2}$):
\begin{equation}
h_{NL}(x)\leq \frac{1}{2}\log_{2}\Big(2\pi e\Big(\sigma^{2}+\frac{2}{\lambda^{2}}\Big)\Big)
\end{equation}

The lower limit is a consequence of the entropy power inequality (as we may treat the Normal-laplace distribution as arising from the sum of two independent variables, one Gaussian, and one Laplacian):
\begin{equation}
\frac{1}{2}\log_{2}\Big(2\pi e\Big(\sigma^{2}+\frac{2}{\lambda^{2}}\Big(\frac{e}{\pi}\Big)\Big)\Big)\leq h_{NL}(x)
\end{equation}
The difference between the upper and lower limits is only:
\begin{equation}
\frac{1}{2}\log_{2}\Big(\frac{2+\lambda^{2}\sigma^{2}}{2e/\pi + \lambda^{2}\sigma^{2}}\Big)
\end{equation}
which is a gap of only $0.06$ bits, for $\sigma=83.819$ps, and $\lambda=0.0127$/ps (i.e., $12.7$ GHz).

\newpage

\section{Phase of the beat}\label{AppPhaseDrift}

\begin{figure}[ht]
\includegraphics[width=0.5\linewidth]{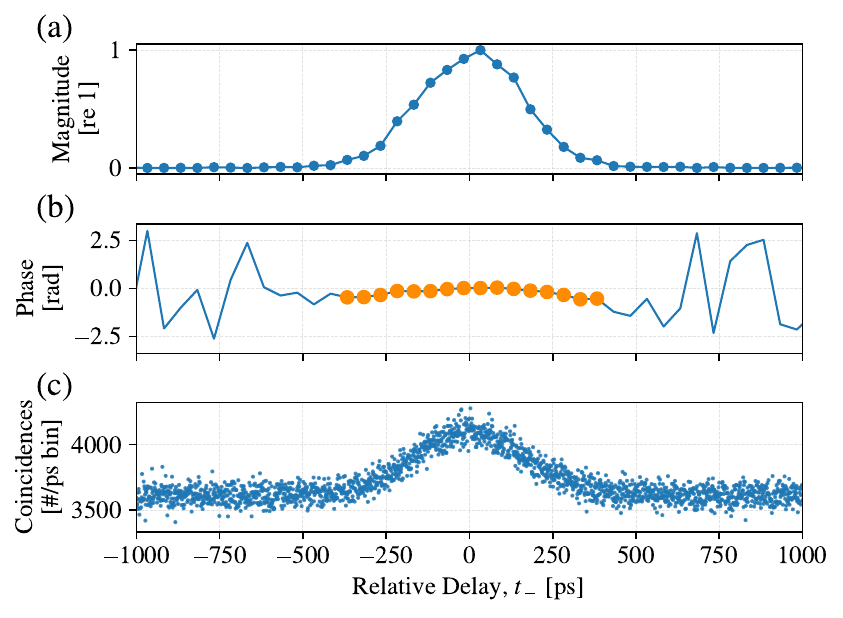}
\caption{(a) Beat magnitude, (b) beat phase, and (c) coincidence counts, each as a function of the difference time across the coincidence peak (dotted line, centered near $6950$~ps). Orange points mark the region where the beat magnitude supports a reliable phase estimate, used for the fit.}\label{phasetriple}
\end{figure}

\subsection{The difference-time phase ramp}
The cross terms when expanding out $R_{c}(t_{1},t_{2})$ in  Eq.~\eqref{Rct1t2} carry the phase $\Omega_{+}t_{+}+\Omega_{-}t_{-}$, and the summed-arrival-time analysis of the main text uses only the first term. The second is measurable on the same data. Sorting the coincidences into bins of time difference and evaluating the beat of each bin at the fixed sum offset yields one complex amplitude per bin, whose phase is $\Omega_{-}t_{-}$ plus the argument of the envelope $\tilde \psi^{*}(0,t_{-})$ and a static offset. Near the center of the coincidence peak the envelope term is stationary, so the phase ramps linearly in the difference time with slope $\Omega_{-}$.

\begin{figure}[ht]
\includegraphics[width=0.8\linewidth]{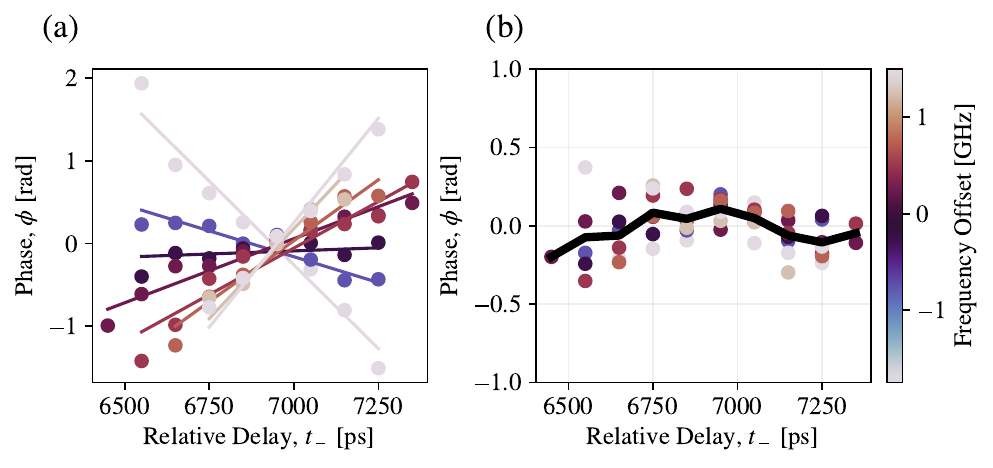}
\caption{(a) Beat phase versus difference time for several placements of one local oscillator across its resonance, each at the same sum offset $\Omega_{+}=2\pi\times1$~MHz, with linear fits. The slope of the ramp is $\Omega_{-}$ and reverses sign as the laser crosses the resonance center. (b) Residuals of the linear fits.}\label{phaseramp}
\end{figure}

\begin{figure}[ht]
\includegraphics[width=0.6\linewidth]{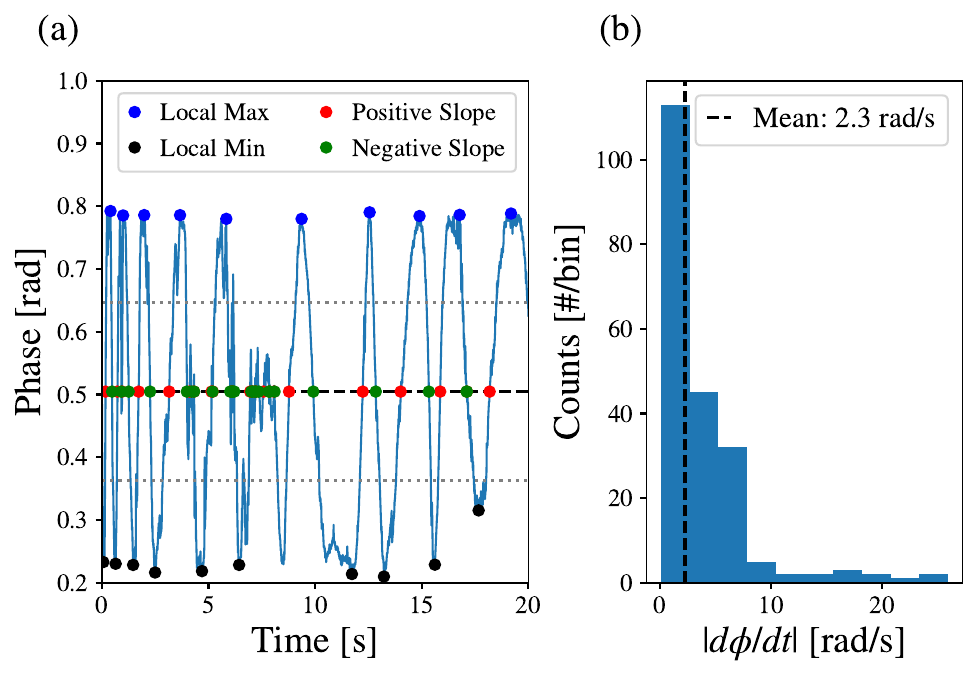}
\caption{(a) Beat phase versus time at zero programmed offset, with slopes and extrema marked. (b) Histogram of the slopes; the mean drift is $2.3$~rad/s.}\label{phasedrift}
\end{figure}

Figure~\ref{phasetriple} shows the beat magnitude, the extracted phase, and the coincidence counts across the peak, with the phase fit restricted to the region where the magnitude supports a reliable estimate. Figure~\ref{phaseramp} shows the ramp for several placements of one local oscillator within its resonance, all at the same sum offset. The slope tracks the placement and reverses sign as the laser crosses the resonance center, as the definition of $\Omega_{-}$ requires, and the residuals reflect the envelope's own phase together with the finite confidence region. The measurement resolves a sub-gigahertz difference-direction frequency through the phase of a megahertz beat, which no detector could resolve as an intensity modulation, and it verifies directly the separable phase structure on which the main-text analysis rests.

\subsection{Drift and block processing}
With both local oscillators locked to the same frequency, the extracted beat phase measures the residual relative phase of the interferometer. It wanders at about $2.3$~rad/s on average (Fig.~\ref{phasedrift}). Coherent integration much beyond the characteristic drift time would smear the beat, so the record is processed in one-second blocks and the block spectra are combined. The block length trades the $2\pi/T$ resolution of each block against accumulated drift, and it affects the noise floor but not the spectral shape (Fig.~\ref{TimeStabilitySample}b). Drift and windowing both only broaden the peak, preserving the width as an upper bound.

\newpage

\section{Energy-conservation via classical nonlinear optics}\label{AppConservation}
One may derive the equations of classical nonlinear optics from Maxwell's equations, and quantize the resulting fields to get the equations of motion for the down-converted field (as seen in \cite{loudon2000quantum,agarwal2013quantum,scully1997quantum}). The only caveats to this is to ensure that the non commuting nature of quantized versions of classical fields is taken into account, and to quantize the appropriate field to obtain a consistent set of equations \cite{quesada2017you}. In what follows, we show how energy-conservation at the single-photon level may be understood in the context of classical nonlinear optics.

To begin, the wave-equation describing nonlinear optics in media \cite{boyd2007nonlinear} is given as:
\begin{equation}
\nabla^{2}\vec{E}(\vec{r},t) - \frac{n^{2}}{c^{2}}\frac{\partial^{2}\vec{E}(\vec{r},t)}{\partial t^{2}} =\frac{1}{\epsilon_{0}c^{2}}\frac{\partial^{2}\vec{P}^{NL}(\vec{r},t)}{\partial t^{2}},
\end{equation}
where the nonlinear polarization $\vec{P}_{NL}$ comes from the expansion of the displacement field $\vec{D}$ in powers of the electric field $\vec{E}$:
\begin{align}
D_{i}&=\epsilon_{0}\delta_{ij}E_{j}+\epsilon_{0}\chi^{(1)}_{ij}E_{j} + (\epsilon_{0}\chi^{(2)}_{ijk}E_{j}E_{k}+...),\\
\vec{D} &= \epsilon_{0}\vec{E} + \vec{P}_{L} + (\vec{P}_{NL}).
\end{align}
Fourier-transforming to frequency, we get a Helmholtz wave equation (with the nonlinear polarization as a source):
\begin{equation}
\nabla^{2}\vec{E}(\vec{r},\omega) + \frac{n^{2}\omega^{2}}{c^{2}}\vec{E}(\vec{r},\omega) =-\frac{\omega^{2}}{\epsilon_{0}c^{2}}\vec{P}^{NL}(\vec{r},\omega).
\end{equation}
In this equation, strict energy conservation comes automatically from the general time-dependence of the second-order nonlinear susceptibility:
\begin{equation}\label{PnlTimeDependence}
(P_{\!N\!L})_{i}(\vec{r},\!t)\!\equiv\!\epsilon_{0}\chi^{(2)}_{\text{eff}}\!\!\!\int\!\!\! dt_{1}\!dt_{2} R^{(2)}_{ijk}(t_{1},\!t_{2})E_{j}(\vec{r},t-t_{1})E_{k}(\vec{r},t-t_{2}).
\end{equation}
Here, $R^{(2)}_{ijk}$ is a memory function (zero for negative values of $(t_{1},t_{2})$) giving the response of the present $i^{\text{th}}$ component of the nonlinear polarization to past values of the components of the electric field.
Expressing this in terms of frequency, we find:
\begin{align}\label{NLpolEquation}
(P_{\!N\!L})_{i}&(\vec{r},\omega)\!=\!\epsilon_{0}\chi^{(2)}_{\text{eff}}\!\!\int\!\!\! d\omega' \!d\omega''  E_{j}(\vec{r},\omega')E_{k}(\vec{r},\omega'')\delta(\omega\!-\!\omega'\!\!-\!\omega'')\sqrt{2\pi}\left(\!\!\frac{1}{2\pi}\!\!\int\!\! dt_{1}dt_{2} R^{(2)}_{ijk}(t_{1},t_{2}) e^{-i\omega't_{1}}e^{-i\omega''t_{2}}\right),\nn\\
&=\sqrt{2\pi}\epsilon_{0}\chi_{\text{eff}}^{(2)}\int d\omega' E_{j}(\vec{r},\omega')E_{k}(\vec{r},\omega-\omega')\tilde{R}_{ijk}(\omega',\omega-\omega')
\end{align}
where here, $\tilde{R}_{ijk}(\omega',\omega'')$ is the Fourier transform of the memory function. The Dirac delta function in frequency arises by integrating over time the factors of the exponentials dependent on $t$. Overall, we find here that the contributions to the nonlinear polarization $\vec{P}_{NL}(\vec{r},\omega)$  at frequency $\omega$ can only arise from those frequency components of the electric fields that add (positively or negatively) to that same frequency, giving us explicit energy conservation. 

What the Fourier transform of the memory function gives us is information on the range of \emph{pairs} of frequencies that may add to $\omega$. Knowing that this bandwidth may span over $100$nm for particularly broad phase matching \cite{JavidUltraBroadbandSPDC2021,katamadze2013intracavity,ODonnell:07}, the effective memory time can be at the femtosecond to picosecond scale.

\newpage

\section{Detector Bandwidth} \label{detectorbandwidthAppendix}
In this appendix, we show ancillary experimental data, including: how our detector jitter time depends on the threshold we use to register a photon count; and our effective characterization of the bandwidth of our measurement scheme with our hardware.

\begin{figure}[ht]
\includegraphics[width=0.95\linewidth]{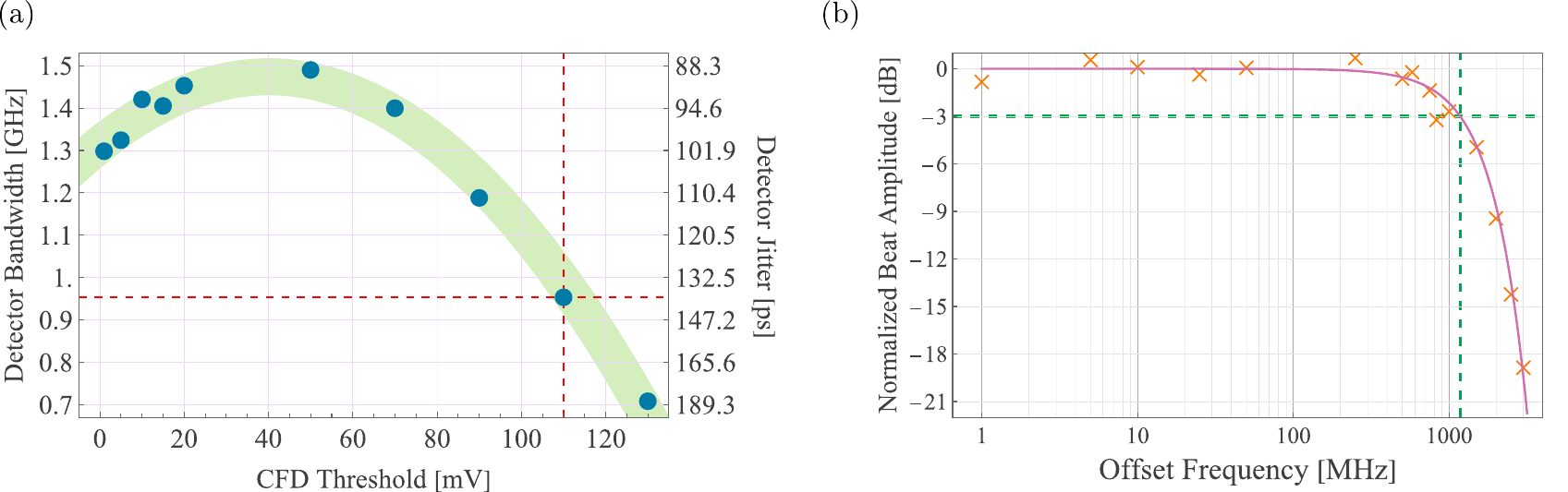}
\caption{(a) A dual-axis plot of both the calculated detector bandwidth and extracted jitter time taken from fitting normal-Laplace distributions to a series of coincidence histograms, differing by their Constant Fraction Discriminator (CFD) threshold used to register detection events. The dashed lines signify respective values used to generate the roll-off plot to the right, while the shaded curved band is to guide the eye for the overall trend of the data. (b) A roll-off plot of the normalized beat amplitude (dB) as a function of the offset frequency (MHz). The $\times$ points represent the amplitude of the beats taken from datasets with the local oscillators placed at varying frequency offsets with respect to each other(one being held stationary). The solid curve is a gaussian fit centered at zero frequency offset such that $\sigma = 1.002$ GHz, giving a $3$ dB point $\approx 1.180$ GHz.}
\label{bandwidthvsjitter}
\end{figure}

In Fig.\ref{bandwidthvsjitter}a, we show how the constant fraction discriminator (CFD) threshold affects the measured jitter time and detector bandwith of our coincidence counting hardware. We took a series of coincidence histograms for different CFD threshold settings, and through extracting out the gaussian $\sigma$ parameter from a normal-Laplace distribution fit to the histogram, obtained the jitter time. As a function of jitter $\sigma$ in ps, the detector bandwidth in GHz is given by $\frac{10^{3}}{2\pi \sigma}\!\sqrt{\log(2)}$, allowing us to make a dual axis plot. To guide the eye, we have placed a parabolic background curve showing the overall trend of these data. The dashed lines denote the specific CFD threshold value of $110$mV, and bandwidth $0.953$GHz, which computes to a jitter of $139.0$ps.

In Fig.~\ref{bandwidthvsjitter}b, we have used the CFD threshold setting of $110$mV, and generated a series of data from the coincidence counts of the Dual Heterodyne source for different detunings of the local oscillator laser from its nominal value. From these data, we compute the frequency spectrum $|\tilde{R}_{c}(\omega_{+})|^{2}$, and plot the height of the peak of the dual-heterodyne signal. Given that our detectors have finite bandwidth, we see that the height of this peak diminishes for larger detunings. In doing so, we can estimate a $3$dB roll-off bandwidth for our setup of approximately $1.180$GHz. Note: For a Gaussian pulse of 3dB bandwidth (HWHM) of $1.118$GHz (corresponding to $\sigma_{f}=1.002$GHz), this yields a Fourier-transform-limited-width in time $\sigma_{t}=79.386$ps, which is rather close to our experimentally extracted jitter time $\sigma_{t}=83.819$ps, suggesting that our detection bandwidth is primarily constrained by detector jitter.

\newpage

\end{document}